\RequirePackage{fix-cm}
\documentclass[]{fairmeta}

\usepackage{amsmath,amsfonts,bm}

\def\eqref#1{equation~\ref{#1}}

\def\1{\bm{1}}

\def\vx{{\bm{x}}}

\def\mS{{\bm{S}}}

\DeclareMathAlphabet{\mathsfit}{\encodingdefault}{\sfdefault}{m}{sl}
\SetMathAlphabet{\mathsfit}{bold}{\encodingdefault}{\sfdefault}{bx}{n}

\def\gD{{\mathcal{D}}}

\def\gL{{\mathcal{L}}}

\newcommand{\E}{\mathbb{E}}

\newcommand{\R}{\mathbb{R}}

\DeclareMathOperator*{\argmin}{arg\,min}

\usepackage{url}
\usepackage{amsmath}
\usepackage{amssymb}
\usepackage{enumitem}
\usepackage{pifont}
\usepackage{adjustbox}  %
\usepackage{array}  %
\usepackage[safe]{tipa}  %
\usepackage{colortbl}  %

\newcommand{\method}{SpeechReader}
\newcommand{\stext}{SpectroText}

\definecolor{pbrule}{HTML}{4B5563}
\definecolor{pbhead}{HTML}{EEF1F5}
\definecolor{pbbody}{HTML}{FBFBFC}
\newtcolorbox{promptbox}[2][]{%
  breakable, enhanced, sharp corners, boxrule=0.5pt, colframe=pbrule,
  colback=pbbody, coltitle=black, colbacktitle=pbhead,
  fonttitle=\footnotesize\bfseries, title={#2},
  left=4pt, right=4pt, top=3pt, bottom=3pt,
  boxsep=1pt, toptitle=1.5pt, bottomtitle=1.5pt, #1}

\definecolor{qyes}{HTML}{15803D}
\definecolor{qno}{HTML}{B91C1C}
\newcommand{\cmark}{\textcolor{qyes}{\ding{51}}}

\definecolor{tblockgray}{gray}{0.9}
\newcommand{\tblock}[2]{\multicolumn{#1}{c}{\cellcolor{tblockgray}\textit{#2}}}
\newcommand{\tablenote}[1]{\par\vspace{2pt}{\scriptsize #1\par}}

\title{\method{}: Text LLMs Understand, Edit, and Generate Speech without Ever Hearing It}

\author[1,2,*]{Yi-Jen Shih}
\author[2]{Haohe Liu}
\author[2]{Puyuan Peng}
\author[1]{David Harwath}
\author[2]{Abdelrahman Mohamed}

\affiliation[1]{The University of Texas at Austin}
\affiliation[2]{FAIR, Meta Superintelligence Labs}

\contribution[*]{Work done at Meta}

\abstract{Recent speech LLMs can both listen and speak, typically by adapting a text LLM to speech representations.
However, this adaptation demands substantial paired data and training compute, and often degrades the underlying text LLM's capabilities.
We instead ask whether speech can be represented solely in plain text so that any frozen text LLM can process it directly.
We propose \method{}, whose encoder describes an utterance's spectrogram in \stext{}, a plain-text sequence of phones annotated with their duration, pitch, loudness, and spectral shape in physical units.
A decoder trained via reconstruction synthesizes speech from any \stext{}, preserving linguistic content, timing, and most acoustic properties.
A frozen text LLM can then read, edit, and generate speech through \stext{}, guided by a syntax definition, and optionally few-shot examples or a learned skill.
Evaluated across speech understanding, editing, and voice cloning, frontier text LLMs that have never heard audio perform strongly on most tasks even zero-shot, with few-shot prompting and learned skills yielding further gains.
They achieve up to \textbf{83.7\%} accuracy on the speech questions of MMAU test-mini, outperforming every open speech LLM that we evaluate, and surpass the best closed-weight and open speech LLMs on compositional edits in SpeechEditBench by 6.9 and 10.4 points, while a learned skill reduces voice-cloning word error rate on Seed-TTS-eval from 28.6\% to \textbf{5.4\%}.
\method{} also unlocks new capabilities, such as multi-turn feedback speech editing.
Finally, our analyses show that an LLM's acoustic-phonetic knowledge predicts its performance with \stext{}, suggesting that \method{} will naturally improve as text LLMs advance. The entire pipeline, from the \stext{} representation to the learned skills, remains human-readable and interpretable.
}

\date{December 24, 2026}
\correspondence{\email{yjshih@utexas.edu}}
\metadata[Demo]{\url{https://atosystem.github.io/SpeechReader-Demo}}

\begin{document}

\maketitle
\makeatletter\global\@topnum\z@\makeatother

\section{Introduction}
\label{sec:intro}
\begin{figure}[t]
\centering
\includegraphics[width=\textwidth]{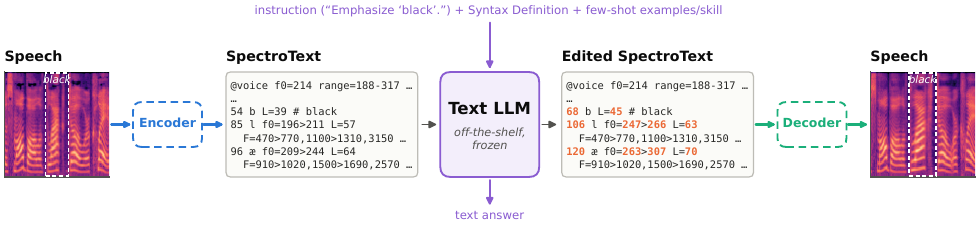}
\caption{\textbf{Overview of \method{}.}
An encoder converts speech into \stext{}, a plain-text format listing each phone alongside its duration, pitch, loudness, and spectral shape.
Given the \stext{}, an instruction, the syntax definition, and few-shot examples (or a skill), a frozen, off-the-shelf text LLM either responds in text or generates modified \stext{}, which a decoder synthesizes back into speech.
In this example, DeepSeek-V4-Pro emphasizes ``black'' by lengthening its phones and raising their pitch and loudness (modified values highlighted in orange).}
\label{fig:concept}
\end{figure}

Speech is the most natural form of human communication and is rapidly becoming a primary interface between humans and machines. Beyond linguistic content, spoken utterances convey rich paralinguistic information, such as pitch, timing, loudness, and voice quality, that encodes emphasis, emotion, attitude, and speaker identity. Recent speech large language models (Speech LLMs) incorporate speech as input, output, or both~\citep{openai24_gpt4o,kyutai24_moshi,xu25_qwen3omni}, enabling open-ended spoken dialogue, spoken instruction following, and reasoning over both what is said and how it is spoken.

Speech processing begins by converting raw audio into representations, and what makes a representation effective depends on different perspectives.
From an information-theoretic perspective~\citep{alemi18_brokenelbo}, a representation is characterized by its \emph{rate}, which measures how compactly it encodes the input, and its \emph{distortion}, which measures the error of reconstructing the input from it.
\citet{tschannen18_recent} add a third property, \emph{usefulness} for downstream tasks, which rate and distortion alone do not capture.
Traditionally, usefulness has been judged by how easily a trained model, such as a lightweight prediction head, can extract task-relevant information from the representation~\citep{bengio13_representation,yang21_superb}.

In this work, we look at speech representations in terms of \emph{completeness} and \emph{readability}.
\emph{Completeness} captures how faithfully a representation preserves the speech signal, corresponding to low distortion.
\emph{Readability} revisits usefulness for the era of large language models (LLMs).
Modern LLMs, together with their agent harnesses, have become highly capable, yet they operate primarily in text~\citep{yao22_react,schick23_toolformer,glmteam26_glm5}.
Rather than asking what a trained head can decode, we consider a specific form of usefulness, asking whether an off-the-shelf text LLM can process a representation without additional training.
Concretely, we call a speech representation \emph{readable} when it can be expressed in pure natural language and each of its elements describes an interpretable unit of speech, such as a phone, a word, or an utterance.
Such a representation lets an LLM reason over speech step by step in text~\citep{wei22_cot,deepseekai25_r1}, while also allowing people to read the representation directly.

Existing speech representations generally trade completeness against readability.
The spectrogram illustrates this divide clearly.
By recording energy across frequency bands over time, it preserves nearly all acoustic information.
Neural vocoders can reconstruct the waveform from it~\citep{kong20_hifigan,lee22_bigvgan}, and spectral features such as log-mel spectrograms and MFCCs remain standard for recognition~\citep{davis80_mfcc,radford22_whisper} and synthesis~\citep{shen17_tacotron2}.
Yet each value only indexes a time frame and frequency bin, leaving phones, pitch, and formants implicit in patterns.
Most modern speech models likewise build on \emph{latent} representations, including spectrogram encoder outputs~\citep{radford22_whisper}, self-supervised learning (SSL) features~\citep{baevski20_wav2vec2,chen22_wavlm,mohamed22_ssl_review}, and neural audio codec tokens~\citep{zeghidour22_soundstream,defossez22_encodec,guo26_discrete_tokens}.
While these can approach spectrogram-level completeness, their values carry no meaning outside the model that produced them and remain unreadable to off-the-shelf LLMs.
Using them therefore requires training per-task prediction heads~\citep{yang21_superb} or fine-tuning a text LLM on paired speech and text~\citep{zhang23_speechgpt,chu24_qwen2audio,qwenteam26_qwen35omni}.
This leaves the acoustic evidence behind model outputs opaque, and fine-tuning further demands large paired datasets for each new LLM while degrading its general text capabilities~\citep{xiang25_modality_gap,hsiao25_forgetting,chen26_voicebench}.

\emph{Readable} representations make the opposite compromise.
Transcripts augmented with paralinguistic tags or voice descriptions are interpretable and can be processed zero-shot by text LLMs for recognition~\citep{latif25_emoannotation,wu25_speechcuellm} and synthesis~\citep{guo23_prompttts,lyth24_parlertts,diwan25_paraspeechcaps}.
However, they fall far short of completeness.
Their scope is limited to predefined categories, their tags are acoustically underspecified because a label like \emph{happy} can describe very different signals, and their granularity stays at the utterance or word level even though pitch, loudness, and timing shift from phone to phone.
\emph{Hybrid} representations sit between these extremes, keeping words and sometimes coarse prosody in text while encoding the remaining acoustics as learned embeddings or tokens~\citep{an24_funaudiollm,qian25_prosodylm,wang25_stcts,wang25_tadicodec}.
As a result, LLMs can read \emph{what} was said, but not precisely \emph{how} it was said.

Ideally, a speech representation would be as complete as a spectrogram and as readable as a transcript.
We draw inspiration from \emph{spectrogram reading}, the practice by which trained experts interpret spectrograms directly.
Over decades, phoneticians have built a body of knowledge that describes speech acoustics in words.
For instance, vowels differ in their formant frequencies, stops in their bursts and voice onset times, and fricatives in their noise spectra~\citep{fant71_acoustic_theory,stevens98_acoustic_phonetics}, while pitch, duration, and loudness carry intonation, stress, and emphasis.
Using this knowledge, experts can identify the phones of an utterance from its spectrogram alone~\citep{potter47_visible_speech,zue79_spectrogram_reading}, showing that the underlying acoustic cues can be stated in words.
Motivated by this observation, we hypothesize that if LLMs have absorbed similar phonetic and acoustic knowledge during pretraining, expressing these cues in text may allow them to process speech directly.

Building on this hypothesis, we propose \method{}, which turns a spectrogram into a plain-text description that combines much of the spectrogram's completeness with the readability of a transcript (Fig.~\ref{fig:concept}).
An encoder built from off-the-shelf tools and models extracts the phones, pitch, loudness, formants, and spectral envelope of an utterance and writes them as \emph{\stext{}}, a plain-text representation with one line per phone in standard physical units.
We also train a decoder to reconstruct the original spectrogram from \stext{}.
Because the LLM only reads and writes text, this encoder and decoder allow a frozen LLM to listen and speak without fine-tuning, preserving all of its abilities, such as reasoning~\citep{wei22_cot,deepseekai25_r1} and tool use~\citep{schick23_toolformer,yao22_react}, as well as the agent harnesses built around it.
\method{} also provides interpretability at three levels.
First, \stext{} itself can be read directly by people because every measurement describes a phone, a pause, or the whole utterance in familiar units.
Second, the LLM's reasoning is interpretable, as it applies acoustic-phonetic knowledge to these values in text so a person can follow each step.
Third, any task-specific skills the LLM acquires are written in plain text grounded on the acoustic knowledge, allowing people to inspect and verify the speech patterns they describe.

To test whether \method{} generalizes across tasks and LLMs, we pair it with five frontier text LLMs, four with open weights and one closed-weight, and evaluate them on speech understanding (MMAU test-mini), instruction-guided speech editing (SpeechEditBench) and zero-shot voice cloning (Seed-TTS-eval).
We also test whether common techniques for adapting LLMs without training, namely zero-shot, few-shot prompting and learned skills, carry over to speech.
Beyond these speech processing tasks, we build a multi-turn feedback speech editing task to showcase an application that prior speech LLMs cannot easily handle.
People rarely know the exact size of the edit they want, but they can easily tell whether an attempt went too far or not far enough.
The task simulates such a listener, who guides the LLM toward a hidden target over several turns with relative feedback alone.
In the zero-shot setting, the LLMs answer 72.9 to 83.7\% of the speech questions of MMAU test-mini, and GPT-6 Astra beats every open speech LLM that we run (at most 80.9\%).
Every LLM also succeeds in 93 to 96\% of the prosody edits of SpeechEditBench, against at most 66\% for published speech LLMs.
Few-shot examples and learned skills improve the LLMs further, raising MMAU test-mini accuracy by up to 4.4 points (GPT-6 Astra reaches 76.2\%) and cutting the voice-cloning word error rate of all four open LLMs two- to fivefold, to 5.4 to 6.3\%.
Our contributions are summarized as follows:
\begin{enumerate}[wide, labelwidth=!, labelindent=0pt]

\item \textbf{A new paradigm for speech representation.}
Instead of adapting LLMs to speech, \method{} adapts speech to LLMs by converting spectrograms into \stext{}, a plain-text acoustic-phonetic representation paired with a reconstruction decoder.
This lets frozen text LLMs listen and speak without fine-tuning while achieving far greater completeness than rich transcripts.

\item \textbf{Broad generalization without fine-tuning.}
Across five frontier text LLMs, \method{} generalizes over public benchmarks covering speech understanding, editing, and voice cloning (Sec.~\ref{sec:evaluation}), plus a new multi-turn feedback editing task (Sec.~\ref{sec:mfse}).
We also show that training-free methods such as few-shot prompting and learned skills transfer directly to speech.

\item \textbf{Analyses of how \method{} works.}
Through ablations and scaling studies, we show that \method{} benefits from stronger LLMs and relies on their acoustic-phonetic knowledge (Sec.~\ref{sec:ablation} and~\ref{sec:probe}).
Qualitative examples further confirm interpretability across \stext{}, the LLM's reasoning, and the learned skills (Sec.~\ref{sec:traces}).

\end{enumerate}

\section{Related Work}
\label{sec:related}

\textbf{Speech representations.}
Representations are commonly evaluated by their rate and distortion~\citep{alemi18_brokenelbo}, as well as their downstream utility~\citep{bengio13_representation,tschannen18_recent}.
For speech, SUPERB measures this utility by training a lightweight prediction head on frozen features for each task~\citep{yang21_superb}.
Traditionally, spectral features such as log-mel spectrograms and mel-frequency cepstral coefficients have served as inputs to speech recognizers~\citep{davis80_mfcc,radford22_whisper} and as intermediate representations for synthesizers paired with waveform vocoders~\citep{shen17_tacotron2,kong20_hifigan}.
Self-supervised learning (SSL) models instead extract continuous frame-level features from unlabeled audio~\citep{baevski20_wav2vec2,hsu21_hubert,chen22_wavlm}, which can be quantized into discrete units for textless speech modeling~\citep{lakhotia21_gslm}.
Neural audio codecs learn discrete tokens directly through reconstruction, using an encoder to map waveforms to tokens and a decoder to reconstruct them~\citep{zeghidour22_soundstream,defossez22_encodec,kumar23_dac,zhang23_speechtokenizer,casanova25_nanocodec}.
These continuous and discrete paradigms are reviewed by \citet{mohamed22_ssl_review} and \citet{guo26_discrete_tokens}.
Although codec tokens approach the fidelity of spectrograms at a few kilobits per second, they share a key limitation with SSL features and encoder hidden states.
Their acoustic evidence is encoded in latent values meaningful only to the originating model, rendering them unreadable to both humans and text LLMs.
\method{} retains the encoder-decoder structure of a codec but constrains the bottleneck to text in a fixed, fully specified syntax and replaces the learned encoder with standard acoustic measurements.
Every value in the representation thus carries a meaning already familiar to the reader.

\textbf{Speech LLMs and the gap to text LLMs.}
To integrate these representations into text LLMs, speech LLMs either attach a speech encoder via a fine-tuned adapter on paired data~\citep{chu23_qwenaudio,chu24_qwen2audio,tang23_salmonn,gong23_ltu,goel25_audioflamingo3,liu25_voxtral} or extend the LLM vocabulary with discrete speech tokens to enable speech generation~\citep{zhang23_speechgpt,rubenstein23_audiopalm,nguyen24_spiritlm,zeng24_glm4voice}.
This progression extends to end-to-end spoken dialogue models~\citep{openai24_gpt4o,kyutai24_moshi,fang24_llamaomni,xie24_miniomni,kimiteam25_kimiaudio,huang25_stepaudio,wu25_stepaudio2,xu25_qwen25omni,xu25_qwen3omni,xiaomi25_mimoaudio,qwenteam26_qwen35omni}.
Benchmarks such as MMAU evaluate how well these systems perceive and reason over speech and general audio~\citep{sakshi24_mmau}.
On the generation side, zero-shot text-to-speech (TTS) models clone voices from short reference recordings~\citep{anastassiou24_seedtts,chen24_f5tts,wang25_maskgct,du25_cosyvoice3}, while speech editing systems modify audio through transcript edits~\citep{peng24_voicecraft} or natural-language instructions~\citep{yan25_minguniaudio,yan25_stepaudioeditx}.
Multi-interaction TTS further allows users to refine speaking style across multiple turns of feedback~\citep{kanagawa25_multitts}.
Although recent surveys synthesize this landscape~\citep{cui24_speechllm_survey,peng25_speechllm_survey,arora25_slm_landscape}, empirical analyses show that speech LLMs still lag behind their text backbones on equivalent spoken queries, and that speech training degrades core LLM capabilities~\citep{xiang25_modality_gap,hsiao25_forgetting,chen26_voicebench}.
Recent efforts to strengthen reasoning in large audio language models~\citep{ma25_audiocot,xie25_audioreasoner} face a similar bottleneck, as the acoustic evidence underlying their reasoning remains hidden in unreadable embeddings that cannot be verified against the original recording.
Existing remedies attempt to close this gap by freezing the LLM and training only speech modules~\citep{wang24_freezeomni}, aligning speech-model outputs with the text backbone~\citep{wang23_blsp,lu25_desta2,lu25_desta25}, interleaving text and speech during training~\citep{nguyen24_spiritlm}, or projecting speech closer to the text embedding space using prosody embeddings~\citep{cui26_textproslm} or mixtures of token embeddings~\citep{hsu26_cgate}.
While these strategies narrow the gap, they all rely on paired speech data and require retraining the speech modules for every new LLM.
In contrast, \method{} adapts speech directly to the LLM.
The LLM remains frozen, all speech-specific learning is offloaded to a decoder trained purely via reconstruction, and any text LLM can be plugged in without modification.

\textbf{Rich transcripts and hybrid representations.}
Rich transcripts make aspects of the voice readable by writing them directly into text.
Speech recognizers insert tags for emotions and vocal events such as laughter~\citep{an24_funaudiollm,liao25_nvspeech,xue26_nvvspeech}, dialogue transcripts incorporate speaker age, gender, and emotion~\citep{thebaud25_speakertags}, captioning models describe speaking style in natural language~\citep{xu24_secap,yamauchi24_stylecap}, and audio LLMs output transcripts alongside paralinguistic cues and background sounds in a unified structured format~\citep{zhang26_uas}.
Text LLMs consume these verbal or utterance-level descriptions to recognize emotion~\citep{latif25_emoannotation,santoso24_emoannotation,wu25_speechcuellm} or generate empathetic responses in spoken dialogue~\citep{yan24_perceptiveagent,zhang26_prism}, while style captions and inline tags steer text-to-speech systems~\citep{guo23_prompttts,ji24_textrolspeech,lyth24_parlertts,jin24_speechcraft,diwan25_paraspeechcaps,borisov25_nonverbaltts,liao25_nvspeech}.
However, such descriptions compress word- or utterance-level acoustics into a handful of predefined categories.
Even a faithful description may not enable a synthesizer to reproduce the original audio~\citep{zhu26_beyondcaptions}, as Table~\ref{tab:reconstruction} also demonstrates.
Hybrid representations bridge rich transcripts and latent features by keeping words and sometimes coarse prosody in text while encoding remaining acoustics in learned vectors.
For instance, tagged transcripts~\citep{an24_funaudiollm}, word-level prosody tokens~\citep{qian25_prosodylm}, or sparse prosody values~\citep{wang25_stcts} are paired with speaker or style embeddings, whereas TaDiCodec conditions the decoding of its 6.25\,Hz tokens on the transcript~\citep{wang25_tadicodec}.
Closest to our work, recent systems express finer acoustic detail as text for understanding tasks, including vowel-level prosody for emotion recognition~\citep{wang26_vowelprompt}, phone sequences for pronunciation assessment~\citep{chen25_textpa}, and human-readable audio features enabling text-only LLMs to answer questions~\citep{taheri25_sarlm,mousavi26_l2r} or rate speech~\citep{chandra26_trace}.
In generation, LLMs have been used to suggest prosodic edits for controllable text-to-speech~\citep{sigurgeirsson24_styles}, and LLM agents can convey short sounds and symbolic music through measured acoustic descriptors written in English~\citep{rossi26_lac}.
In contrast, \stext{} represents every phone in an utterance using physical measurements.
This representation is complete enough for a decoder to resynthesize the speech, allowing a single readable format to support understanding, editing, and generation.

\textbf{Text as an interface to other modalities.}
LLMs and their agent harnesses operate in text, reasoning step by step~\citep{wei22_cot,deepseekai25_r1} and invoking tools~\citep{schick23_toolformer,yao22_react}.
They also improve without training via few-shot examples~\citep{brown20_gpt3}, LLM-optimized prompts and contexts~\citep{yang23_opro,yuksekgonul24_textgrad,agrawal25_gepa,zhang25_ace}, reusable skills~\citep{zhang25_agentskills} that agents write and refine themselves~\citep{wang23_voyager,alzubi26_evoskill}, and multi-turn feedback~\citep{madaan23_selfrefine,shinn23_reflexion,wang24_mint}.
Prior work often exposes other modalities to LLMs by serializing them as text.
Captions and object lists link images across foundation models~\citep{zeng22_socratic,berrios23_lens}, while LLMs compose vision modules through generated programs~\citep{gupta23_visprog,suris23_vipergpt}.
Similarly, LLMs reason over images written as graphics programs~\citep{qiu24_sgp}, forecast time series formatted as digit strings~\citep{gruver23_llmtime}, and compose music in ABC notation~\citep{yuan24_chatmusician}.
For audio, LLM agents instead invoke speech and audio models as external tools~\citep{huang23_audiogpt,shen23_hugginggpt,liu25_wavjourney,kuan24_speechcopilot}, which limits them to operations exposed by those tools.
Because \stext{} is purely text, the LLM can directly edit or synthesize speech without task-specific tools, allowing the training-free methods above to transfer directly to speech (Sec.~\ref{sec:evaluation}).

\section{\method{}}
\label{sec:method}
\begin{figure}[t]
\centering
\includegraphics[width=\textwidth]{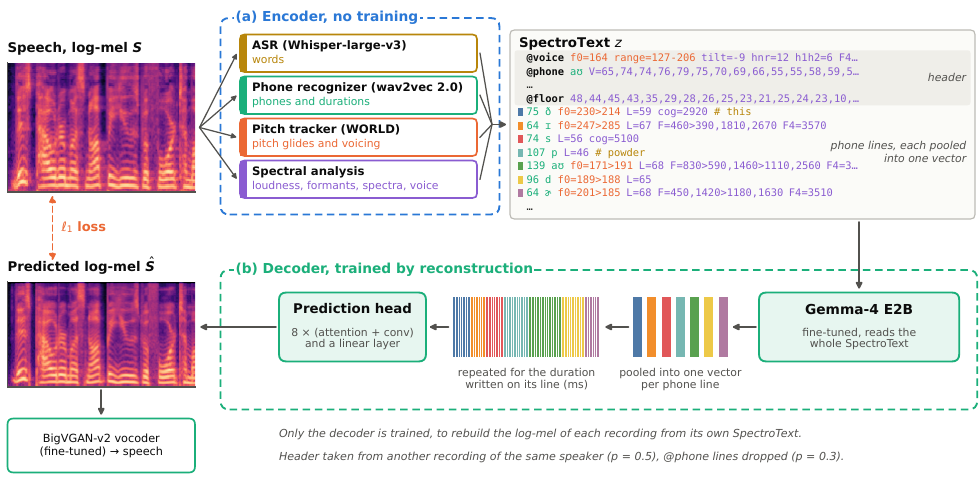}
\caption{\textbf{Encoder, decoder, and training objective of \method{}.}
(a) The encoder runs fixed analysis tools on the input speech and formats the measurements as \stext{} $z$, color-coded by source tool.
(b) The decoder processes $z$ with a fine-tuned Gemma-4 E2B, pools one vector per phone line, and repeats it across the line's duration. A prediction head then predicts the log-mel spectrogram $\hat{\mS}$, which a fine-tuned BigVGAN-v2 vocoder converts to speech.
Only the decoder is trained, minimizing the $\ell_1$ loss between $\hat{\mS}$ and the ground-truth spectrogram $\mS$.
Dashed boxes mark the encoder and the decoder, in the colors of Fig.~\ref{fig:concept}.
}
\label{fig:method}
\end{figure}

\method{} follows the autoencoder structure of neural audio codecs, in which an encoder maps speech to an intermediate representation and a decoder reconstructs the speech from it (Fig.~\ref{fig:method}).
Such systems differ mainly in how they constrain this intermediate representation.
Codecs constrain its size through its dimension and frame rate, and quantize it with a single codebook~\citep{oord17_vqvae}, a stack of residual codebooks~\citep{zeghidour22_soundstream,defossez22_encodec,kumar23_dac} or a fixed scalar grid~\citep{mentzer23_fsq}.
Some also add losses that tie parts of it to chosen features, distilling semantic content into the first codebook~\citep{zhang23_speechtokenizer} or separating content, prosody and timbre~\citep{ju24_naturalspeech3}.
\method{} instead requires the intermediate representation to be plain text that follows a fixed syntax and whose values are all acoustic measurements grounded in human knowledge of speech.
These constraints fix what the encoder must compute, so we write it as a deterministic program instead of learning it, using off-the-shelf models and signal processing to extract the words, phones, pitch, loudness, formants and spectral envelope of an utterance and to write them in this syntax (Sec.~\ref{sec:encoder}).
Let $\vx$ be a waveform and $\mS \in \R^{F \times T}$ its log-mel spectrogram with $F$ bands and $T$ frames.
An encoder $E$ writes the utterance in \stext{} $z$, a string of plain text, a decoder $D_\theta$ predicts the spectrogram back from $z$, and a vocoder $V$ turns the spectrogram into a waveform,
\begin{align}
z = E(\vx), \qquad \hat{\mS} = D_\theta(z), \qquad \hat{\vx} = V(\hat{\mS}).
\label{eq:pipeline}
\end{align}
Unlike the encoder of a codec, $E$ has no parameters, and its intermediate representation $z$ is text in a fixed and fully specified syntax rather than a sequence of indices into a learned codebook.
Only the decoder is trained, to reconstruct each training utterance from its own \stext{},
\begin{align}
\theta^\star = \argmin_\theta \; \E_{\vx \sim \gD} \big[ \gL\big(D_\theta(E(\vx)),\, \mS\big) \big],
\label{eq:objective}
\end{align}
so training needs neither labels nor paired text.
At inference, a text LLM $M$ sits between the encoder and the decoder.
Given an instruction $q$, it reads $z$ and returns either a text answer or new \stext{} $z' = M(q, z)$, which is decoded into speech as $V(D_{\theta^\star}(z'))$.
The LLM is never updated and only ever reads and writes text.

\subsection{Encoder}
\label{sec:encoder}
\begin{table}[t]
\centering
\caption{\textbf{The fields of \stext{}}, in the order in which they appear, with what each one indicates and how the encoder measures it. Spectra are 17 levels at fixed frequencies from 0 to 8\,kHz, read from the BigVGAN-v2 log-mel spectrogram, and every level in dB is relative rather than calibrated (Appendix~\ref{sec:app_syntax}).}
\label{tab:syntax}
\footnotesize
\begin{tabular}{@{}l l p{0.28\linewidth} p{0.43\linewidth}@{}}
\toprule
Line & Field & Indicates & Measured with \\
\midrule
\texttt{@voice} & \texttt{f0}, \texttt{range} & typical pitch of the speaker and its spread & median and 10th and 90th percentiles of the pitch track in vowels \\
 & \texttt{tilt} & brightness and vocal effort & slope of the voice spectrum from 0.5 to 5\,kHz, in dB per octave \\
 & \texttt{hnr} & noise in the voice, such as breathiness & harmonics-to-noise ratio from Praat through Parselmouth~\citep{boersma01_praat,jadoul18_parselmouth}, over the voiced frames \\
 & \texttt{h1h2} & breathy or pressed phonation & first minus second harmonic in vowels, from the CheapTrick envelope of WORLD, corrected for F1 and F2 \\
 & \texttt{F4}, \texttt{vtl} & size of the vocal tract & mean fourth formant, and length from the spacing of the formants \\
 & \texttt{V} & average timbre of the voice & mean spectrum of the louder voiced frames \\
\texttt{@phone} & \texttt{V}, \texttt{F}, \texttt{L}, \texttt{d}, \texttt{cog} & how the speaker usually realizes each phone & medians over the tokens of that phone \\
\texttt{@floor} & 17 levels & background noise & 10th percentile of each spectral band \\
\midrule
phone & \texttt{<ms> <phone>} & the phone and its duration, \texttt{\_} for a pause & wav2vec~2.0 phone recognizer with CTC~\citep{graves06_ctc}, pauses where silence lasts at least 80\,ms \\
 & \texttt{f0=a>b} & intonation, as a glide across the phone & WORLD Harvest with voicing from a harmonic tracker, line fitted to log F0, on voiced phones \\
 & \texttt{L} & loudness & mean frame level below 8\,kHz \\
 & \texttt{F=F1,F2,F3}, \texttt{F4} & vowel quality and articulation & mel-LPC on the log-mel spectrogram, on vowels and sonorants \\
 & \texttt{cog} & place of frication & centre of gravity of the 1 to 8\,kHz spectrum, on fricatives and affricates \\
 & \texttt{\# word} & the recognized word & Whisper-large-v3, aligned to the phones with CMUdict \\
\bottomrule
\end{tabular}
\end{table}

The encoder is a fixed pipeline that takes only raw audio as input and outputs a plain-text description of its spectrogram in a formal syntax, leveraging off-the-shelf models and signal processing tools~(Fig.~\ref{fig:method}a). Specifically, Whisper-large-v3~\citep{radford22_whisper} transcribes the words, while a wav2vec~2.0 phone recognizer~\citep{xu22_phoneme_recognition} identifies the phones and their boundaries, which are then aligned to the words using the CMUdict pronunciation dictionary~\citep{weide98_cmudict}.
Pitch is extracted via the Harvest tracker from WORLD~\citep{morise16_world,morise17_harvest}, with voicing determined jointly using a harmonic tracker on the spectrogram. Formants, loudness, and spectral envelopes are measured directly from the BigVGAN-v2~\citep{lee22_bigvgan} log-mel spectrogram (24\,kHz, 100 bands, 10.7\,ms hop), the same representation predicted by the decoder.
The harmonics-to-noise ratio is computed with Praat~\citep{boersma01_praat} through Parselmouth~\citep{jadoul18_parselmouth}, and the harmonic levels for H1--H2 come from the CheapTrick envelope of WORLD~\citep{morise15_cheaptrick}.

The syntax of \stext{} consists of a header that describes the speaker and the recording, followed by one line per phone or pause in time order (Fig.~\ref{fig:method}a).
The header opens with an \texttt{@voice} line, which profiles the voice of the speaker with the median pitch and its range, the spectral tilt, the harmonics-to-noise ratio, the H1--H2 difference, the mean fourth formant, the vocal-tract length and an average spectrum at 17 fixed frequencies.
Optional \texttt{@phone} lines then give how this speaker usually realizes each phone, through its typical spectrum, formants, loudness and duration.
A \texttt{@floor} line closes the header with the spectrum of the background noise.
Each following line gives the duration in milliseconds and the phone in IPA, or an underscore for a pause, and then the measurements that apply to it, namely a pitch glide in Hz on voiced phones, the loudness in dB, the formants F1 to F4 in Hz on vowels and sonorants, and the spectral centre of gravity on fricatives and affricates.
The recognized word is written as a comment on the first line of each word.
Every value is a physical quantity with a unit, so the meaning of each field is common knowledge rather than an learned latent feature.
Table~\ref{tab:syntax} lists every field with what it indicates and how it is measured, and Appendix~\ref{sec:app_syntax} gives the details.

\subsection{Decoder}
\label{sec:decoder}

The decoder reconstructs the spectrogram from \stext{} (Fig.~\ref{fig:method}b).
Its backbone, Gemma-4 E2B~\citep{gemmateam26_gemma4}, encodes the whole \stext{}, and the hidden states of the tokens of each line are pooled into one vector per line.
Each line vector is repeated for the duration of its line and combined with features of the position of each frame within the line.
A prediction head of eight Transformer blocks~\citep{vaswani17_transformer} with convolution modules~\citep{gulati20_conformer} then contextualizes the frames, and its linear output layer regresses the log-mel spectrogram $\hat{\mS}$.

A BigVGAN-v2 vocoder, fine-tuned for 40k steps on 100k regression outputs of the decoder, turns $\hat{\mS}$ into a the resulting waveform.
In preliminary experiments, a flow-matching output~\citep{lipman22_flowmatching} and this regression output, each with its own fine-tuned vocoder, performed on par, so we use regression throughout.
We attribute this to the detail of \stext{}, which leaves little uncertainty about the spectrogram for a generative head to model.
The detail that regression smooths away is restored instead by fine-tuning the vocoder on the decoder's outputs.

\subsection{Training}
\label{sec:training}

The loss $\gL$ of Eq.~\ref{eq:objective} is an $\ell_1$ distance between log-mel spectrograms (Fig.~\ref{fig:method}b), with weight 1 on the bands below 8\,kHz and 0.1 above.
To enhance the robustness of the decoder, for half of the training utterances with a speaker label, the \texttt{@voice} and \texttt{@phone} lines come from another recording of the same speaker, so the decoder has to take the voice from the header.
Also, the \texttt{@phone} lines are also dropped from 30\% of the training examples.
We train for 91,600 steps, or 7.5 epochs, on 64 H200 GPUs, which takes 25 hours (Appendix~\ref{sec:app_training}).

\section{Evaluation}
\label{sec:evaluation}
\begin{table}[t]
\centering
\caption{\textbf{Evaluated speech tasks and prompt settings.} ZS, DS, FS, and SK denote zero-shot, decoder-sheet, few-shot, and skill settings; all keep the LLM frozen and vary only the prompt context. Checkmarks indicate evaluated settings. For understanding tasks, few-shot examples are appended to the syntax definition; for generative tasks, examples and skills build on the decoder sheet. 
}
\label{tab:benchmarks}
\footnotesize
\setlength{\tabcolsep}{4pt}
\begin{adjustbox}{max width=\linewidth}
\begin{tabular}{l >{\raggedright\arraybackslash}p{3.5cm} >{\raggedright\arraybackslash}p{5.6cm} l cccc}
\toprule
& & & & \multicolumn{4}{c}{Prompt settings} \\
\cmidrule(lr){5-8}
Task & Benchmark & Benchmark Purpose & Metric & ZS & DS & FS & SK \\
\midrule
Understanding & MMAU test-mini\newline\citep{sakshi24_mmau} & Information extraction and reasoning on speech, general sound and music clips & Accuracy & \cmark & & \cmark & \\
Editing & SpeechEditBench\newline\citep{zhang26_speecheditbench} & Instruction-guided editing of the content, speaker, prosody, emotion, style, acoustic environment or paralinguistic events & Success Rate & \cmark & \cmark & & \cmark \\
Voice cloning & Seed-TTS-eval (English)\newline\citep{anastassiou24_seedtts} & Zero-shot voice cloning, speaking a new sentence in the voice of a prompt recording & WER, SIM & \cmark & \cmark & \cmark & \cmark \\
\bottomrule
\end{tabular}
\end{adjustbox}
\end{table}

\subsection{Setup}
\label{sec:eval_setup}

We first evaluate \method{} on \emph{reconstruction} to measure how accurately our decoder recovers speech from \stext{}, using test clips of LibriTTS-R~\citep{koizumi23_librittsr}, EmoV-DB~\citep{adigwe18_emovdb}, VoxPopuli~\citep{wang21_voxpopuli} and Common Voice~\citep{ardila19_commonvoice} (Sec.~\ref{sec:recon}).
We then evaluate \method{} with text LLMs across three categories of speech processing tasks (Table~\ref{tab:benchmarks}).
\emph{Speech understanding} assesses whether a text LLM can answer questions about a recording from its \stext{} on MMAU test-mini~\citep{sakshi24_mmau}, whose questions are split evenly among speech, general sound, and music.
\emph{Speech editing} evaluates whether the LLM can modify a real recording as instructed by editing its \stext{}, using the English subset of SpeechEditBench~\citep{zhang26_speecheditbench}, whose eight tasks alter content, speaker, prosody, acoustic environment, emotion, style, or paralinguistic events, either individually or in combination.
\emph{Voice cloning} tests whether the LLM can generate the \stext{} of a new sentence in the voice of a prompt recording on the English subset of Seed-TTS-eval~\citep{anastassiou24_seedtts}.
Across all benchmarks, the LLM receives only the encoded \stext{} without audio and produces pure text. For generative tasks (speech editing and voice cloning), the generated \stext{} is passed to the decoder to synthesize the output audio.
All benchmarks are scored using their official evaluation protocols, except that we read the chosen option more robustly on MMAU test-mini.
Appendix~\ref{sec:app_baselines} lists the prior systems that we compare with on each benchmark.
Beyond these standard tasks, Sec.~\ref{sec:mfse} evaluates a multi-turn feedback speech editing task designed to demonstrate a practical editing scenario enabled by \method{} without additional training.

\textbf{Prompt settings.}
In addition to the \stext{} input and task instruction, we evaluate four prompting settings that supply progressively richer information.
The \emph{zero-shot} setting provides only the syntax definition, explaining each field of \stext{} so that the LLM can read and generate the format.
The \emph{decoder-sheet} setting additionally includes a decoder sheet characterizing how the decoder responds to modifications in \stext{}.
We construct this sheet by perturbing one property at a time, decoding the modified text, and re-encoding the resulting audio to measure both the realized change in the target property and any side effects on other properties.
The \emph{few-shot} setting appends $k$ labeled examples from the same task~\citep{brown20_gpt3}.
The \emph{skill} setting instead supplies a task skill~\citep{zhang25_agentskills}, a concise textual guide written and iteratively refined by a coding agent through trial and error, similar to LLM-driven prompt and context optimization~\citep{yang23_opro,yuksekgonul24_textgrad,agrawal25_gepa,zhang25_ace} and skill discovery~\citep{wang23_voyager,alzubi26_evoskill}.
In each iteration, the LLM applies the current skill to training examples, the outputs are decoded and evaluated using audio metrics, and the agent revises the skill, retaining an update only if it improves performance on a held-out validation set.
Because the decoder sheet is only relevant when synthesizing speech, speech understanding uses only the zero-shot and few-shot settings, whereas speech editing and voice cloning include the decoder sheet and layer few-shot examples or skills on top of it.
Since few-shot prompting requires ground-truth labels, we evaluate it only on tasks where labeled examples are available.
To control experimental resources, we learn skills only on tasks where open-weight models can evaluate outputs during refinement and where our model has room for improvement.
Table~\ref{tab:benchmarks} summarizes the settings evaluated for each task, and Appendix~\ref{sec:app_docs} provides full details for each setting.

\textbf{LLMs.}
A key prerequisite for \method{} is an LLM capable of comprehending and reasoning over structured acoustic signals.
Accordingly, we evaluate five frontier text LLMs selected for their strong knowledge and reasoning capabilities.
Four are open-weight models: DeepSeek-V4-Pro~\citep{deepseekai26_v4}, MiMo-V2.6-Pro~\citep{xiaomi26_mimov26}, GLM-5.3~\citep{glmteam26_glm5}, and Kimi-K3~\citep{kimiteam26_kimik3}.
The fifth is the closed-weight GPT-6 Astra~\citep{openai26_gpt6astra}, at low reasoning effort.
All LLMs receive identical prompts, and the same decoder is used to synthesize all generated \stext{} outputs.

\subsection{Reconstruction}
\label{sec:recon}

\begin{table}[t]
\centering
\caption{\textbf{Reconstruction results.} The topline resynthesizes the ground-truth mel spectrogram with the off-the-shelf BigVGAN-v2 vocoder. WER and SIM denote word error rate and speaker similarity, respectively. LTR, EmoV, VoxP and CV denote LibriTTS-R test-clean, EmoV-DB, VoxPopuli and Common Voice. Wideband PESQ and mel/STFT distances require frame-level alignment and are therefore defined only for timing-preserving systems; mel and STFT distances are pooled across the four sets. Bold indicates the best system per column (excluding top references). Systems are grouped by representation: \emph{readable} (every component is a word or a label, or a physical measurement of a word, a phone or the whole utterance, such as its pitch or loudness), \emph{latent} (all components are learned vectors or codes, such as speaker embeddings or codec tokens), and \emph{hybrid} (a combination of both).
}
\label{tab:reconstruction}
\small
\setlength{\tabcolsep}{4pt}
\begin{adjustbox}{max width=\linewidth}
\begin{tabular}{l cccc cccc cccc cc}
\toprule
& \multicolumn{4}{c}{WER$\downarrow$} & \multicolumn{4}{c}{SIM$\uparrow$} & \multicolumn{4}{c}{PESQ$\uparrow$} & \multicolumn{2}{c}{Distance$\downarrow$} \\
\cmidrule(lr){2-5} \cmidrule(lr){6-9} \cmidrule(lr){10-13} \cmidrule(lr){14-15}
Setting & LTR & EmoV & VoxP & CV & LTR & EmoV & VoxP & CV & LTR & EmoV & VoxP & CV & Mel & STFT \\
\midrule
Original recordings & 2.24 & 4.20 & 13.28 & 5.27 & -- & -- & -- & -- & -- & -- & -- & -- & -- & -- \\
Topline (BigVGAN-v2)~\citep{lee22_bigvgan} & 2.25 & 4.32 & 13.92 & 5.26 & 0.97 & 0.97 & 0.97 & 0.97 & 4.36 & 4.22 & 4.35 & 4.25 & 0.58 & 1.32 \\
\midrule
\tblock{15}{Latent representations} \\
Mimi (2.2 kbps)~\citep{kyutai24_moshi} & 2.71 & 6.52 & 13.23 & 7.47 & 0.84 & 0.82 & 0.88 & 0.87 & 2.93 & 2.73 & 2.78 & 2.55 & 1.59 & 2.11 \\
Mimi (4.4 kbps)~\citep{kyutai24_moshi} & \textbf{2.41} & 5.82 & 13.25 & \textbf{6.41} & \textbf{0.91} & \textbf{0.90} & \textbf{0.93} & \textbf{0.93} & 3.49 & \textbf{3.29} & \textbf{3.22} & 3.14 & 1.40 & 1.95 \\
DAC (6 kbps)~\citep{kumar23_dac} & 2.48 & 6.56 & 13.83 & 6.64 & 0.87 & 0.85 & 0.88 & 0.89 & \textbf{3.51} & 3.28 & 3.19 & \textbf{3.19} & \textbf{1.10} & \textbf{1.77} \\
EnCodec (6 kbps)~\citep{defossez22_encodec} & 2.44 & 5.91 & \textbf{13.19} & 6.58 & 0.87 & 0.87 & 0.90 & 0.90 & 2.77 & 2.62 & 2.67 & 2.70 & 1.36 & 1.98 \\
\midrule
\tblock{15}{Hybrid representations} \\
ProsodyLM~\citep{qian25_prosodylm} & 3.52 & \textbf{5.17} & 16.21 & 6.46 & 0.53 & 0.38 & 0.27 & 0.35 & -- & -- & -- & -- & -- & -- \\
FunAudioLLM~\citep{an24_funaudiollm} & 4.58 & 9.12 & 14.74 & 11.79 & 0.39 & 0.30 & 0.23 & 0.24 & -- & -- & -- & -- & -- & -- \\
STCTS~\citep{wang25_stcts} & 4.05 & 8.29 & 16.63 & 8.59 & 0.34 & 0.24 & 0.22 & 0.26 & -- & -- & -- & -- & -- & -- \\
TaDiCodec~\citep{wang25_tadicodec} & 10.21 & 12.14 & 22.37 & 14.64 & 0.26 & 0.16 & 0.16 & 0.18 & 1.12 & 1.11 & 1.10 & 1.09 & 3.75 & 3.92 \\
\midrule
\tblock{15}{Readable representations} \\
Parler-TTS~\citep{lyth24_parlertts} & 5.28 & 7.10 & 19.90 & 9.95 & 0.19 & 0.10 & 0.04 & 0.10 & -- & -- & -- & -- & -- & -- \\
NVVSpeech~\citep{xue26_nvvspeech} & 8.02 & 14.41 & 23.84 & 16.36 & 0.09 & 0.05 & 0.08 & 0.03 & -- & -- & -- & -- & -- & -- \\
\method{} (ours) & 2.43 & 6.20 & 15.43 & 7.19 & 0.86 & 0.81 & 0.77 & 0.75 & 2.00 & 1.82 & 1.97 & 1.63 & 1.66 & 2.05 \\
\bottomrule
\end{tabular}

\end{adjustbox}
\end{table}

Table~\ref{tab:reconstruction} compares \method{} with nine prior systems, grouped by how much of their representation can be read.
We run every system on the same clips and score it with the same metrics.

\textbf{While entirely readable, \stext{} largely preserves acoustic details and timing.}
The other readable representations keep most of the words but lose almost all of the voice, and the hybrid representations recover only part of it.
\stext{} instead comes close to the latent codecs in speaker similarity.
Its output also keeps the timing of the input, which no other readable representation does.
Keeping this detail makes \stext{} larger than the other readable representations, at 2.38\,kbps after compression, more than ten times their size and about as much as Mimi at 2.2\,kbps.
Its speaker similarity still trails the topline, most of all on VoxPopuli and Common Voice.
This gap is a current limitation, and we leave closing it to future work.

\textbf{Latent codecs reproduce waveforms more faithfully, while \method{} matches their intelligibility.}
Latent codecs outperform \method{} on nearly all signal-level metrics for two main reasons: the expressiveness bottleneck of representing speech in pure natural language, and minor timing errors from phone boundary estimation (aligning frames via dynamic time warping~\citep{sakoe78_dtw} narrows this gap).
In terms of WER, however, \method{} is on par with the codecs on every test set except VoxPopuli, and outperforms the other readable representations on all four.
Ultimately, the higher signal fidelity of codecs involves a tradeoff with readability, as a text LLM cannot interpret discrete codec tokens without dedicated training.

\textbf{\method{}'s decoder tends to render cleaner speech.}
In addition to the reconstruction metrics reported in the table, we evaluate the naturalness of the reconstructed speech using UTMOS~\citep{saeki22_utmos}.
Across all test sets, \method{} consistently achieves higher UTMOS scores than both the vocoder topline and the original recordings.
Averaged over the four sets, \method{} reaches a UTMOS of 4.02, against 3.91 for the original recordings and 3.86 for the topline.
This occurs because \stext{} summarizes background noise using only average spectral values, causing the decoder to synthesize a cleaner background that yields higher UTMOS scores.
Faithfully reproducing background acoustics in future work will require a more detailed representation of background noise.

\subsection{Speech understanding}
\label{sec:understanding}

\begin{table}[t]
\centering
\begin{minipage}[t]{0.56\linewidth}
\vspace{0pt}
\centering
\captionof{table}{\textbf{Speech understanding on MMAU test-mini.} Accuracy on its sound, music and speech questions. We run every system on the same 976 questions. Bold marks the best system in each column.}
\label{tab:mmau}
\footnotesize
\setlength{\tabcolsep}{4pt}
\begin{adjustbox}{max width=\linewidth}
\begin{tabular}{l cccc}
\toprule
System & Sound & Music & Speech & Overall \\
\midrule
\tblock{5}{Speech \& Omni LLMs} \\
Qwen3-Omni-30B-A3B-Instruct & 82.2 & 75.8 & 78.2 & \textbf{78.7} \\
MOSS-Audio-8B-Thinking & 79.4 & 74.2 & 80.9 & 78.2 \\
Step-Audio-R1.1 & 79.4 & \textbf{76.7} & 78.2 & 78.1 \\
Qwen3-Omni-30B-A3B-Thinking & 81.8 & 73.0 & 77.8 & 77.6 \\
Audio Flamingo Next & \textbf{83.1} & 73.6 & 71.1 & 75.9 \\
Audio Flamingo Next-Think & 70.8 & 69.3 & 69.2 & 69.8 \\
MOSS-Audio-8B-Instruct & 75.7 & 70.9 & 61.2 & 69.3 \\
\midrule
\tblock{5}{\method{} with text LLMs (zero-shot)} \\
DeepSeek-V4-Pro & 54.5 & 49.4 & 72.9 & 58.9 \\
MiMo-V2.6-Pro & 63.7 & 60.1 & 76.0 & 66.6 \\
GLM-5.3 & 56.9 & 57.4 & 74.8 & 63.0 \\
Kimi-K3 & 62.8 & 63.2 & 74.8 & 66.9 \\
GPT-6 Astra & 68.6 & 63.2 & \textbf{83.7} & 71.8 \\
\bottomrule
\end{tabular}

\end{adjustbox}
\end{minipage}\hfill
\begin{minipage}[t]{0.42\linewidth}  %
\vspace{0pt}
\centering
\includegraphics[width=\linewidth]{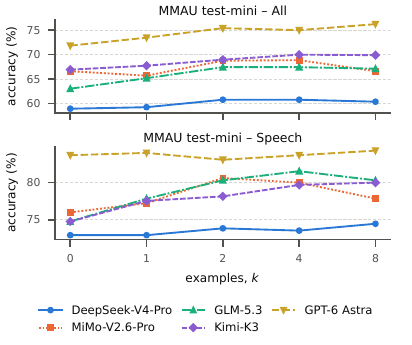}
\captionof{figure}{\textbf{Few-shot prompting on MMAU test-mini}, with $k$ examples of the same task.}
\label{fig:fewshot_und}
\end{minipage}
\end{table}

\textbf{\method{} enables the strongest text LLM to surpass all open speech LLMs on speech, zero-shot.}
Given only the syntax definition, GPT-6 Astra answers 83.7\% of the speech questions of MMAU test-mini, more than every open speech LLM that we run (at most 80.9\%), and the four open LLMs reach 72.9 to 76.0\%, above three of the seven speech LLMs (Table~\ref{tab:mmau}).

\textbf{\method{} works best on pure speech.}
On MMAU test-mini, every LLM is much more accurate on the speech questions than on the sound and music questions (Table~\ref{tab:mmau}).
On sound and music, every text LLM trails every audio LLM.
This gap reflects the speech-specific design of our encoder, which reduces non-speech sound and music clips to sparse pauses and phones.
As a result, five of the seven audio LLMs score higher than every text LLM on MMAU test-mini as a whole, where two thirds of the questions are about sound or music.

\textbf{Few-shot prompting helps further.}
Providing answered examples from the same task further improves most LLMs on MMAU test-mini, by up to 4.4 points, with GPT-6 Astra still improving at $k=8$ (Fig.~\ref{fig:fewshot_und}).

\subsection{Speech editing}
\label{sec:editing}

\begin{table}[t]
\centering
\caption{\textbf{Instruction-guided speech editing on SpeechEditBench} (success rate, \%). An edit succeeds when it achieves the target and keeps the content. Bold marks the best value in each column. Speech LLM speaker editing is not evaluated because the interfaces are not applicable.}
\label{tab:editing}
\scriptsize
\begin{adjustbox}{max width=\linewidth}
\begin{tabular}{l ccccc ccc c}
\toprule
LLM & Content & Speaker & Prosody & Acoustic & Compositional & Emotion & Style & Paralinguistic & Mean \\
\midrule
\tblock{10}{Specialized models} \\
Specialized Models & 84.0 & \textbf{80.5} & 49.0 & \textbf{68.2} & -- & 3.6 & 32.7 & 19.3 & -- \\
\midrule
\tblock{10}{Closed-weight Speech \& Omni LLMs} \\
Gemini-Live & \textbf{98.3} & -- & 61.0 & 40.5 & 12.0 & \textbf{31.1} & 65.7 & 34.0 & -- \\
GPT-Realtime & 97.0 & -- & 66.2 & 33.2 & 11.1 & 13.9 & \textbf{69.0} & \textbf{58.0} & -- \\
\midrule
\tblock{10}{Open-weight Speech \& Omni LLMs} \\
Qwen3-Omni & 73.0 & -- & 39.3 & 42.0 & 6.6 & 2.1 & 18.7 & 21.5 & -- \\
Ming-UniAudio & 73.3 & -- & 31.3 & 26.4 & 0.5 & 5.5 & 21.7 & 16.0 & -- \\
Step-Audio-EditX & 1.7 & -- & 22.3 & 32.8 & 0.5 & 5.3 & 50.0 & 33.0 & -- \\
Kimi-Audio & 49.3 & -- & 10.0 & 8.4 & 1.5 & 1.6 & 12.7 & 5.5 & -- \\
MiMo-Audio-Instruction & 65.3 & -- & 0.7 & 0.4 & 8.5 & 0.3 & 0.0 & 1.0 & -- \\
MiMo-Audio-Base & 32.0 & -- & 2.3 & 2.4 & 2.0 & 0.3 & 6.7 & 1.0 & -- \\
GLM-4-Voice & 33.3 & -- & 31.9 & 18.1 & 5.1 & 1.6 & 9.1 & 9.6 & -- \\
\midrule
\tblock{10}{\method{} with text LLMs (syntax definition, zero-shot)} \\
DeepSeek-V4-Pro & 83.3 & 29.2 & 93.1 & 29.0 & 10.2 & 5.4 & 20.6 & 26.0 & 37.1 \\
MiMo-V2.6-Pro & 77.1 & 28.1 & \textbf{95.8} & 32.8 & 9.2 & 4.6 & 26.7 & 31.3 & 38.2 \\
GLM-5.3 & 86.1 & 39.6 & 94.8 & 28.2 & 11.7 & 6.6 & 20.3 & 27.6 & 39.4 \\
Kimi-K3 & 92.7 & 29.2 & 94.4 & 32.4 & 12.8 & 3.8 & 23.6 & 37.0 & 40.7 \\
GPT-6 Astra & 96.2 & 39.6 & 95.1 & 31.9 & 14.8 & 9.1 & 24.7 & 34.9 & 43.3 \\
\midrule
\tblock{10}{\method{} with text LLMs (syntax definition + decoder sheet)} \\
DeepSeek-V4-Pro & 85.1 & 22.9 & 94.8 & 34.9 & 12.2 & 5.1 & 24.0 & 29.2 & 38.5 \\
MiMo-V2.6-Pro & 87.5 & 30.2 & 95.5 & 33.6 & 14.3 & 5.4 & 26.7 & 32.8 & 40.7 \\
GLM-5.3 & 93.4 & 28.1 & 95.5 & 31.1 & 12.2 & 6.8 & 24.3 & 28.1 & 40.0 \\
Kimi-K3 & 93.8 & 27.1 & 95.1 & 30.7 & 13.3 & 5.2 & 28.4 & 33.9 & 40.9 \\
GPT-6 Astra & 95.5 & 40.6 & 95.5 & 32.4 & 14.8 & 5.0 & 20.9 & 37.5 & 42.8 \\
\midrule
\tblock{10}{\method{} with text LLMs (syntax definition + decoder sheet + skill)} \\
DeepSeek-V4-Pro & 93.1 & 63.5 & 94.8 & 34.9 & 16.8 & 11.1 & 25.0 & 45.8 & 48.1 \\
MiMo-V2.6-Pro & 93.1 & 64.6 & 95.5 & 33.6 & 18.4 & 11.5 & 27.7 & 47.4 & \textbf{49.0} \\
GLM-5.3 & 91.3 & 67.7 & 95.5 & 31.1 & 17.3 & 11.1 & 27.0 & 49.5 & 48.8 \\
Kimi-K3 & 92.4 & 64.6 & 95.1 & 30.7 & \textbf{18.9} & 11.1 & 26.7 & 47.4 & 48.4 \\
GPT-6 Astra & 92.4 & 65.6 & 95.5 & 32.4 & \textbf{18.9} & 11.3 & 25.7 & 47.4 & 48.6 \\
\bottomrule
\end{tabular}
\end{adjustbox}
\tablenote{Prior results are from \citet{zhang26_speecheditbench}.}
\end{table}

\begin{table}[t]
\begin{minipage}[t]{0.56\linewidth}
\vspace{0pt}
\centering
\captionof{table}{\textbf{Zero-shot voice cloning on the English subset of Seed-TTS-eval.} We evaluate \method{} with LLMs on the voice-cloning task and also provide the performance of prior TTS models for reference. WER is the word error rate, SIM is the speaker similarity and UTMOS measures the naturalness.
}
\label{tab:voice_cloning}
\scriptsize
\begin{adjustbox}{max width=\linewidth}
\begin{tabular}{l ccc}
\toprule
 & WER$\downarrow$ & SIM$\uparrow$ & UTMOS$\uparrow$ \\
\midrule
Recordings & 2.14 & 0.734 & 3.52 \\
Ground-truth \stext{}, decoded & 2.65 & 0.589 & 3.81 \\
\midrule
\tblock{4}{Zero-shot TTS models} \\
Qwen3-TTS & 1.54 & 0.708 & 4.16 \\
OmniVoice & 1.60 & 0.741 & 3.91 \\
CosyVoice3 & 2.17 & 0.696 & 3.96 \\
VoxCPM & 1.92 & 0.731 & 3.77 \\
IndexTTS2 & 2.33 & 0.706 & 3.65 \\
F5-TTS & 1.85 & 0.664 & 3.72 \\
ZipVoice & 1.70 & 0.697 & 3.82 \\
MaskGCT & 2.88 & 0.713 & 3.55 \\
\midrule
\tblock{4}{\method{} (syntax definition, zero-shot)} \\
DeepSeek-V4-Pro & 36.1 & 0.389 & 2.27 \\
MiMo-V2.6-Pro & 16.6 & 0.391 & 2.36 \\
GLM-5.3 & 13.7 & 0.394 & 2.45 \\
Kimi-K3 & 13.3 & 0.392 & 2.41 \\
GPT-6 Astra & 5.9 & 0.377 & 2.91 \\
\midrule
\tblock{4}{\method{} (syntax definition + decoder sheet)} \\
DeepSeek-V4-Pro & 28.6 & 0.381 & 2.26 \\
MiMo-V2.6-Pro & 16.3 & 0.391 & 2.37 \\
GLM-5.3 & 13.6 & 0.394 & 2.47 \\
Kimi-K3 & 12.1 & 0.392 & 2.43 \\
GPT-6 Astra & 5.2 & 0.374 & 2.97 \\
\midrule
\tblock{4}{\method{} (syntax definition + decoder sheet + few-shot)} \\
DeepSeek-V4-Pro ($k=4$) & 21.2 & 0.375 & 2.28 \\
MiMo-V2.6-Pro ($k=8$) & 12.6 & 0.383 & 2.44 \\
GLM-5.3 ($k=4$) & 9.5 & 0.386 & 2.61 \\
Kimi-K3 ($k=8$) & 7.9 & 0.386 & 2.63 \\
GPT-6 Astra ($k=4$) & 4.0 & 0.393 & 3.06 \\
\midrule
\tblock{4}{\method{} (syntax definition + decoder sheet + skill)} \\
DeepSeek-V4-Pro & 5.37 & 0.418 & 2.87 \\
MiMo-V2.6-Pro & 5.59 & 0.419 & 2.87 \\
GLM-5.3 & 6.32 & 0.417 & 2.85 \\
Kimi-K3 & 5.86 & 0.420 & 2.87 \\
GPT-6 Astra & 5.63 & 0.421 & 2.88 \\
\bottomrule
\end{tabular}

\end{adjustbox}
\tablenote{Prior results are from \citet{zhu26_omnivoice}.}
\end{minipage}\hfill
\begin{minipage}[t]{0.42\linewidth}
\vspace{0pt}
\centering
\includegraphics[width=\linewidth]{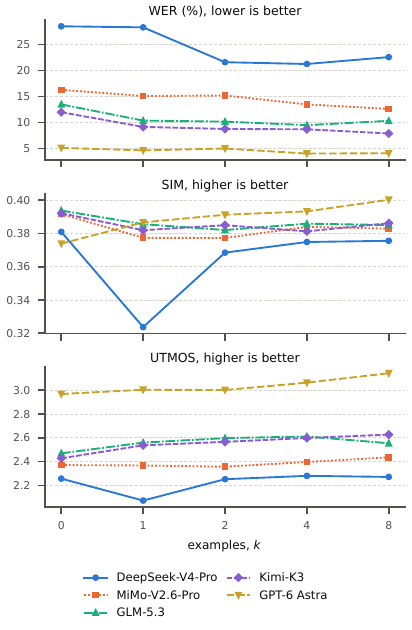}
\captionof{figure}{\textbf{Few-shot prompting on Seed-TTS-eval}, with $k$ answered examples added to the syntax definition and the decoder sheet. WER, SIM and UTMOS are over 1,077 items, and $k=0$ is the same LLM without examples on the same items.}
\label{fig:fewshot_tts}
\end{minipage}
\end{table}

\textbf{With \method{}, strong text LLMs edit speech effectively even zero-shot.}
Given only the syntax definition, every evaluated LLM succeeds on 93--96\% of prosody edits, compared to at most 66\% for published systems, while GPT-6 Astra performs content edits nearly as reliably as the best speech LLMs (Table~\ref{tab:editing}).
Notably, no component is trained for editing; the LLM simply rewrites \stext{}, which the decoder then synthesizes.

\textbf{Low-level edits succeed zero-shot, whereas high-level edits require learned skills.}
Because \stext{} explicitly represents duration, pitch, and loudness, LLMs execute prosody edits directly zero-shot, succeeding on 88--90\% of word-stress items and 93--99\% of pitch or speed changes.
In contrast, speaker, emotion, style, and paralinguistic edits require coordinating multiple acoustic fields in ways the syntax definition does not specify; they remain challenging zero-shot, where published systems still lead.
While the decoder sheet yields only minor gains on these tasks, learned skills provide substantial improvements of 25--41 points on speaker edits and 10--21 points on paralinguistic edits.
Acoustic-environment edits are an exception: because \stext{} retains only an average background-noise spectrum with no room information (and no skill was learned), LLMs rarely add reverberation or ambient sounds (at most 11\% success), whereas noise removal succeeds on 65--78\% of items largely because the decoder defaults to a clean background (Sec.~\ref{sec:recon}).

\textbf{The decoder sheet helps, and learned skills transfer across LLMs.}
Adding the decoder sheet, which characterizes how the decoder renders each field, improves content edits for most LLMs and significantly boosts the overall success rates of DeepSeek-V4-Pro and MiMo-V2.6-Pro.
Skills learned outside the benchmark for five task types yield far larger gains, achieving the highest overall averages in Table~\ref{tab:editing}.
Crucially, these skills are learned with DeepSeek-V4-Pro and transfer without modification to the other four LLMs.

\subsection{Voice cloning}
\label{sec:voice_cloning}

\textbf{The strongest LLM produces far higher-quality speech.}
Given only the prompt's \stext{}, GPT-6 Astra achieves a word error rate two to six times lower than the open LLMs and generates the most natural speech in every setting without a skill (Table~\ref{tab:voice_cloning}).
In contrast, speaker similarity varies little across the evaluated LLMs.

\textbf{Few-shot prompting improves intelligibility, while learned skills improve all three metrics.}
Adding few-shot examples reduces the word error rate of every LLM by a quarter to a third, with little effect on speaker similarity or naturalness (Fig.~\ref{fig:fewshot_tts}).
In contrast, a skill learned with DeepSeek-V4-Pro outside the benchmark simultaneously improves intelligibility, similarity, and naturalness, far outperforming few-shot prompting.
Applied unchanged to the other four LLMs, this skill brings them to comparable scores across all three metrics, indicating that it captures general task principles rather than model-specific habits. For GPT-6 Astra, which is already the strongest baseline, the skill improves only speaker similarity.

\textbf{A gap to dedicated TTS systems remains, primarily in similarity and naturalness.}
Dedicated zero-shot TTS systems remain ahead across all three metrics, particularly in speaker similarity and naturalness (Table~\ref{tab:voice_cloning}).
Speaker similarity is bottlenecked by the decoder, as even ground-truth \stext{} reconstructs with far lower similarity than the original recordings.
Conversely, naturalness is limited by the LLM-generated \stext{}, since reconstructed ground-truth \stext{} sounds more natural than any LLM output.
Closing this gap will require a more detailed \stext{} design and a diverse training of the decoder.

\subsection{Multi-turn feedback speech editing}
\label{sec:mfse}

\begin{figure}[t]
\centering
\includegraphics[width=\textwidth]{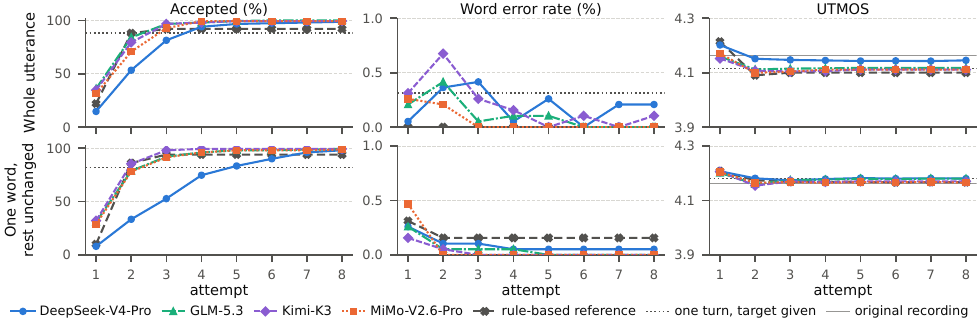}
\caption{\textbf{LLMs reach a hidden pitch target from relative feedback alone.} Share of the 150 dialogues per LLM (50 utterances, 3 sampling seeds) accepted by each attempt (left), and the word error rate and UTMOS of the edits after each attempt (middle and right), when changing the pitch of the whole utterance (top) or of one word while keeping the rest unchanged (bottom). An accepted dialogue keeps its accepted edit. The rule-based reference is a program that reads the same feedback as structured fields (50 dialogues per track). The dotted level is a single turn in which DeepSeek-V4-Pro is told the target pitch in Hz, and the solid gray level is the UTMOS of the original recordings.}
\label{fig:mfse}
\end{figure}

People who edit speech can rarely state the exact change they want, such as a target pitch in Hz, but they can easily say whether an attempt went too far or not far enough.
Unlike the single-turn tasks above, multi-turn feedback speech editing (MFSE) therefore asks a model to reach the intended edit from such relative feedback over several turns.
Training a speech LLM for MFSE would require paired multi-turn data in which every edited recording comes with feedback on it, as built for multi-interaction TTS~\citep{kanagawa25_multitts}, and since that feedback depends on the model's own earlier attempts, such data is hard to collect at scale.
\method{} removes this need, because it works with strong text LLMs as they are and lets them apply their existing abilities, such as refining an answer from feedback over many turns~\citep{madaan23_selfrefine,shinn23_reflexion,wang24_mint}, to speech without any training.
We thus use MFSE as a showcase of how \method{} unlocks new speech tasks with the abilities of text LLMs.

We instantiate MFSE with pitch edits on real recordings, targeting either the entire utterance or a single specified word, which the LLM executes by rewriting the \stext{}.
A programmatic listener holds a hidden target pitch and responds to each decoded attempt solely with relative feedback referencing prior turns, such as ``Now it's too high. Bring it down a little, but keep it higher than attempt 1.''
An attempt is accepted when it reaches the target pitch while preserving lexical content and naturalness, and, for single-word edits, leaving the rest of the utterance unchanged.
Each dialogue allows at most 8 attempts; Appendix~\ref{sec:app_mfse} details the evaluation set, listener implementation, and acceptance criteria.

\textbf{LLMs converge from relative feedback alone.}
Every LLM reaches the hidden target in 98.0 to 100\% of the dialogues, after 1.9 to 3.6 attempts on average (Fig.~\ref{fig:mfse}).
For GLM-5.3, Kimi-K3 and MiMo-V2.6-Pro, 71 to 85\% of the dialogues are accepted by the second attempt, because their steps follow the size that the feedback names, whereas DeepSeek-V4-Pro moves only about two thirds of the named distance and needs more turns.
A second round that edits loudness instead of pitch gives the same picture (Appendix~\ref{sec:app_mfse_loudness}).

\textbf{Feedback beats a single precise instruction.}
Told the target in Hz in a single turn, DeepSeek-V4-Pro succeeds in only 88\% (whole utterance) and 82\% (one word) of the cases, against 98.7\% and 98.0\% with feedback.
A rule-based program that reads the same feedback as structured fields reaches 92\% and 94\%, because it ignores the listener's complaints about lost words or naturalness, which the LLMs act on.

\textbf{LLMs reach the target without degrading the speech.}
After every attempt, the edits stay intelligible and natural, with word error rates below 1\% and UTMOS close to that of the original recordings (Fig.~\ref{fig:mfse}).
The LLMs also leave the unedited parts intact, as the rest of the utterance moves by a median of only 0.14 to 0.16 semitones when one word is edited.
Whole-utterance edits keep the intonation of the original, with a correlation of 0.96 to 0.97 between the per-word pitch of the edit and of the original.

\section{Ablation}
\label{sec:ablation}
\begin{table}[t]
\centering
\caption{\textbf{Ablation of \stext{}.} Each ablated decoder is retrained, with its own fine-tuned vocoder, without the formants (\texttt{F}, \texttt{F4}) of the phone lines or without the \texttt{@voice} and \texttt{@phone} lines of the header. Clips and metrics are those of Table~\ref{tab:reconstruction}, with the mel and STFT distances pooled across the four sets. LTR, EmoV, VoxP and CV denote LibriTTS-R test-clean, EmoV-DB, VoxPopuli and Common Voice.}
\label{tab:ablation}
\small
\setlength{\tabcolsep}{3.5pt}
\begin{adjustbox}{max width=\linewidth}
\begin{tabular}{l cccc cccc cccc cc}
\toprule
& \multicolumn{4}{c}{WER$\downarrow$} & \multicolumn{4}{c}{SIM$\uparrow$} & \multicolumn{4}{c}{PESQ$\uparrow$} & \multicolumn{2}{c}{Distance$\downarrow$} \\
\cmidrule(lr){2-5} \cmidrule(lr){6-9} \cmidrule(lr){10-13} \cmidrule(lr){14-15}
Decoder input & LTR & EmoV & VoxP & CV & LTR & EmoV & VoxP & CV & LTR & EmoV & VoxP & CV & Mel & STFT \\
\midrule
\method{} & 2.43 & 6.20 & 15.43 & 7.19 & 0.856 & 0.807 & 0.774 & 0.749 & 2.00 & 1.82 & 1.97 & 1.63 & 1.66 & 2.05 \\
\quad w/o line formants & 2.49 & 6.07 & 15.08 & 7.51 & 0.831 & 0.798 & 0.741 & 0.714 & 1.91 & 1.78 & 1.86 & 1.56 & 1.70 & 2.10 \\
\quad w/o \texttt{@voice}, \texttt{@phone} & 2.46 & 6.86 & 15.28 & 7.65 & 0.776 & 0.752 & 0.633 & 0.578 & 1.71 & 1.60 & 1.65 & 1.38 & 1.85 & 2.23 \\
\bottomrule
\end{tabular}

\end{adjustbox}
\end{table}

To evaluate the contribution of each component in \stext{}, we conduct an ablation study by training variants of \method{} with different syntax elements removed and measuring their reconstruction performance.
The first ablation removes all formants from the phone lines, and the second removes the \texttt{@voice} and \texttt{@phone} lines from the header.
All ablated decoders are trained under identical settings.
The results are reported in Table~\ref{tab:ablation}.

\textbf{The header carries the identity of the speaker.}
Without the \texttt{@voice} and \texttt{@phone} lines, speaker similarity falls on every test set, by 0.094 over all 6,720 clips, while the word error rate rises by only 0.09 points.
The signal metrics drop as well, with PESQ 0.28 lower and the mel distance 0.19 higher, as the header also gives the typical spectrum of each phone of the speaker.
These lines take about half of the tokens of \stext{}, and the voice depends on them far more than on the formants of the phone lines.

\textbf{Formants on the phone lines carry part of the voice.}
Removing the formants from the phone lines, while the header keeps the typical formants of each phone, lowers speaker similarity by 0.025 and PESQ by 0.08, and raises the word error rate by 0.06 points.

\section{Analysis}
\label{sec:analysis}

\subsection{Acoustic-phonetic knowledge predicts how well an LLM uses \stext{}}
\label{sec:probe}
\label{sec:scaling}

\begin{figure}[t]
\centering
\includegraphics[width=\textwidth]{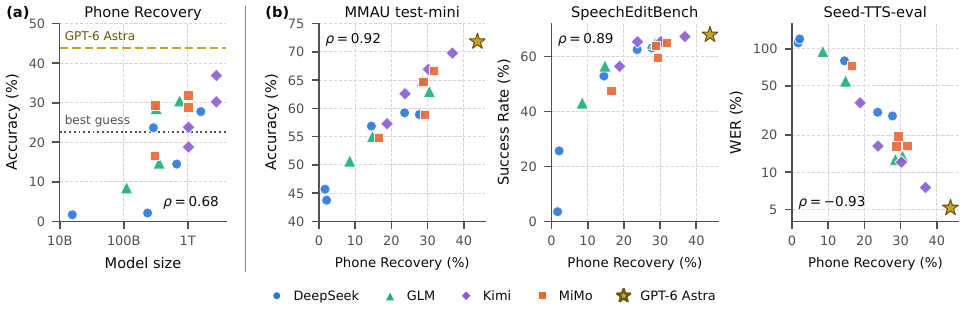}
\caption{\textbf{LLMs that read phones better use \stext{} better.} Each dot is an open LLM and the star is GPT-6 Astra. (a) Phone Recovery accuracy against the number of parameters, with GPT-6 Astra, whose size is undisclosed, as a dashed line and, as a dotted line, the best guess, which names the most frequent phone of each pattern of fields. (b) The three benchmarks against Phone Recovery accuracy. MMAU test-mini is zero-shot, and the other two benchmarks add the decoder sheet. SpeechEditBench covers the 1,017 items scored without an LLM judge. $\rho$ is the Spearman correlation over the 17 open LLMs.}
\label{fig:phoneid_scatter}
\end{figure}

Every LLM receives the same \stext{} and the same prompts, yet some use it far better than others (Sec.~\ref{sec:evaluation}).
One candidate explanation is acoustic-phonetic knowledge, which lets an expert relate the patterns of a spectrogram to speech sounds~\citep{zue79_spectrogram_reading}.
Text LLMs show some phonological~\citep{suvarna24_phonologybench} and auditory~\citep{ok26_auditorybench} knowledge in text, and vision-language models rarely identify spoken words from spectrogram images~\citep{loakman25_seeing}, but whether text LLMs can read phones from acoustic measurements is a separate question.
We therefore design Phone Recovery, a task that asks the LLM to recover the phones of real speech from their measurements.
We take the \stext{} of 1,000 LibriTTS-R test utterances from 69 speakers, chosen to flatten the distribution of phones, replace every phone symbol with a placeholder, and remove the word comments and the \texttt{@phone} lines.
Given only the syntax definition, the LLM must name each of the 47,321 masked phones from its duration, pitch, loudness, formants and spectral fields (Appendix~\ref{sec:app_phoneid}).
For a broader comparison, we also evaluate 13 more LLMs from the same four open LLM families~\citep{deepseekai24_v2,deepseekai25_r1,glmteam25_glm45,kimiteam25_kimik2,xiaomi26_mimov2flash}, covering older generations and different sizes, on Phone Recovery.
We also calculate the correlation between Phone Recovery accuracy and the performance on our three main benchmarks.

\textbf{LLMs read phones from their measurements.}
Every LLM that reasons names far more phones than a random guess, and GPT-6 Astra names 43.8\% of them exactly.
The open LLMs of the main experiments also beat a guess of the most frequent phone of each pattern of fields, and durations alone give almost nothing, so the LLMs use the pitch, formant and spectral values.
The errors of GPT-6 Astra mostly stay within a phone class, since it identifies whether a phone is a vowel or a consonant in 89.9\% of the cases and its voicing in 83.1\%, but its place of articulation in only 61.2\%.

\textbf{The LLMs that read phones best use \stext{} best.}
Across the 17 open LLMs, Phone Recovery ranks the LLMs almost as each benchmark does, with Spearman correlations of 0.89 to 0.93 in absolute value, whereas their number of parameters ranks them less faithfully, with 0.72 to 0.79 (Fig.~\ref{fig:phoneid_scatter}b).
Phone Recovery accuracy itself rises with the number of parameters, but newer LLMs of a similar size read phones much better (Fig.~\ref{fig:phoneid_scatter}a).
The progress of text LLMs thus carries over to speech, without any training on our side.

\subsection{\method{} is interpretable from representation to skills}
\label{sec:traces}

\begin{figure}[t]
\centering
\includegraphics[width=\textwidth]{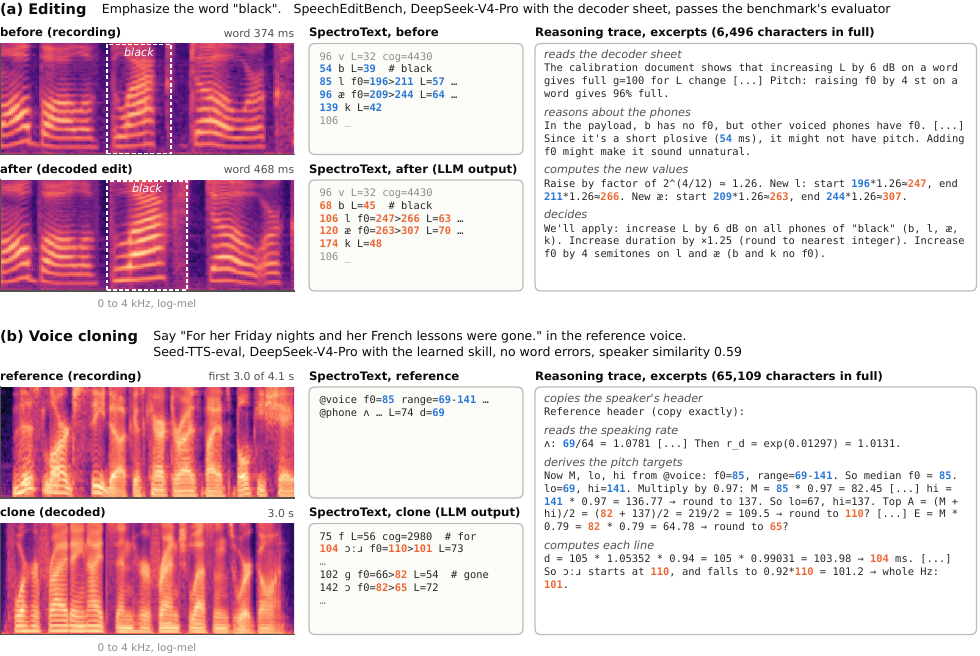}
\caption{\textbf{The reasoning of an LLM over \stext{} can be checked against its input.} Excerpts cut verbatim from the reasoning traces of DeepSeek-V4-Pro, for (a) an edit from SpeechEditBench, with the decoder sheet, and (b) voice cloning on Seed-TTS-eval, with the learned skill, next to the spectrograms and the \stext{} lines that the reasoning is about. Blue marks values that the LLM reads from the input and orange the values it writes into its output. Fields that the excerpts do not use, such as the formants, are elided (\ldots), [...] marks omitted text, and the labels above the excerpts are ours. Appendix~\ref{sec:app_traces} gives trace (a) in full and the passages of trace (b) that hold the excerpts.}
\label{fig:traces}
\end{figure}

\method{} is interpretable at three levels, in \stext{} itself, in the reasoning traces of the text LLMs and in the learned skill documents.

\textbf{\stext{} is readable.}
Every value in \stext{} is a physical measurement with its unit, such as a duration in milliseconds, a pitch in hertz or a loudness in decibels, so a person can read the \stext{} of a recording and check each value against the audio.
Codec models instead carry their acoustic evidence in tokens and embeddings that cannot be read (Sec.~\ref{sec:related}).

\textbf{The reasoning of the LLM is grounded in the measurements.}
Because every value is a measurement, an LLM that analyzes, edits or writes speech states its evidence as values that a reader can look up in the input.
To emphasize a word, DeepSeek-V4-Pro quotes the four lines of the word, takes the size of each change from the decoder sheet, reasons that the short plosive /b/ carries no pitch, and computes every new pitch value from the old one, so each value it writes traces back to a quoted value and a stated rule (Fig.~\ref{fig:traces}a).
To clone a voice with the learned skill, it copies the header lines of the reference and derives the speaking rate from the durations of its phones and the pitch targets from its voice line.
It then computes every value that it writes from these numbers and the rules of the skill, so the clone starts at the 110\,Hz derived from the reference's pitch and ends at the 65\,Hz of the final fall (Fig.~\ref{fig:traces}b).

\textbf{The learned skills are readable too.}
A learned skill is plain text in the same units, so it states the patterns of speech that skill learning found, and a person can read, check and reuse them.
The emotion skill, for instance, makes happy speech about 6 semitones higher, with a wider pitch range, shorter pauses and 4\,dB more loudness, and sad speech 3.5 semitones lower, with a flatter contour, 70\% longer sounds and 8\,dB less loudness (Appendix~\ref{sec:app_docs}).
What a fine-tuned speech LLM learns, in contrast, stays hidden in its weights.

\section{Conclusion}
\label{sec:conclusion}

We propose \method{}, a new paradigm for speech representation that adapts speech to text LLMs rather than adapting text LLMs to speech. Built from off-the-shelf tools, our encoder maps an utterance to \stext{}, a human-readable sequence of phones annotated with duration, pitch, loudness, and spectral shape in physical units, while a trained decoder reconstructs any \stext{} back into speech. 
By preserving rich vocal and temporal detail directly in plain text, \method{} eliminates the need for paired training data or modified LLM architectures. 
This fully interpretable representation enables faithful speech reconstruction and allows five frontier text LLMs, without any fine-tuning, to achieve strong performance in understanding, generation, and interactive refinement. Because the LLM is never trained, \method{} immediately adopts each new generation of text LLMs alongside their reasoning and agentic ecosystems. More fundamentally, we hope this work prompts a rethinking of how we represent speech and other modalities. Rather than compressing sensory signals into opaque latent tokens that require computationally costly alignment, representing them in structured forms grounded in human knowledge directly connects perception to the world knowledge and reasoning power of frontier text LLMs. Ultimately, we show the potential that plain text can serve as a unified interface between sensory modalities and language models.

\section{Limitations}
\label{sec:limitations}
\textbf{Domain and language scope.}
The encoder transcribes only words and phones, turning other sounds and music into pauses or sparse phones.
As a result, every text LLM trails every audio LLM on the sound and music subsets of MMAU test-mini.
Additionally, non-verbal vocalizations such as laughter, coughs, and sighs are not yet supported, and both the encoder and decoder are limited to English.

\clearpage
\newpage
\bibliographystyle{assets/plainnat}
\bibliography{references}

\clearpage
\newpage
\beginappendix
\section{The \stext{} syntax}
\label{sec:app_syntax}

\stext{} consists of a header followed by one line per phone or pause in chronological order, as shown in Fig.~\ref{fig:method}a.
Table~\ref{tab:syntax} in Sec.~\ref{sec:encoder} summarizes every field written by the encoder, along with its acoustic meaning and measurement procedure.
The encoder first converts audio to 16\,kHz, resamples it to 24\,kHz to compute the BigVGAN-v2 log-mel spectrogram (natural-log Slaney mel, 100 bands up to 12\,kHz, hop size of 256 samples, or 93.75 frames per second), and derives all quantities from either the waveform or this spectrogram.
Spectra comprise 17 levels in dB at 0, 150, 300, 450, 600, 800, 1000, 1250, 1500, 1850, 2250, 2750, 3350, 4100, 5000, 6200, and 8000\,Hz interpolated from the log-mel spectrogram, where levels are relative ($8.686 \ln(\cdot) + 90$ of the mel magnitude) rather than calibrated.
Words are obtained via Whisper-large-v3 decoding in English, with word boundaries extracted from cross-attention alignment and snapped to phone boundaries.
Phones are produced by greedy CTC decoding~\citep{graves06_ctc} using \texttt{facebook/wav2vec2-lv-60-espeak-cv-ft}~\citep{xu22_phoneme_recognition} restricted to 59 English espeak tokens, placing boundaries at the midpoint of blank gaps and inserting pauses for silent runs of at least 80\,ms.
A CMUdict~\citep{weide98_cmudict} edit-distance alignment then maps the phones to words.
A frame is labeled voiced if either a harmonic tracker on the spectrogram flags it as such, or WORLD does so while energy below 0.5\,kHz exceeds energy between 2.5 and 7.6\,kHz by a clear margin.
When voiced, the assigned pitch takes the WORLD value if it lies within half an octave of the spectrogram estimate.
Durations are quantized to integer milliseconds aligned to the frame grid, while pitch, loudness, and spectral levels are rounded to integers, formants and the centre of gravity use 10\,Hz steps, and vocal-tract length uses 0.1\,cm steps.
No ground-truth transcript or label ever enters \stext{}, and speaker identities are used exclusively during training to select the recording supplying the header (Sec.~\ref{sec:training}).

\section{Decoder architecture, training and hyperparameters}
\label{sec:app_training}

\textbf{Architecture.}
The text reader is Gemma-4 E2B~\citep{gemmateam26_gemma4} (35 layers, width 1536), fully fine-tuned except for its frozen token and per-layer embedding tables.
For each line of \stext{}, the token hidden states, including the comment, are pooled by concatenating their mean with the final token representation, followed by layer normalization and a linear projection to 768 dimensions.
Header lines emit no frames of their own and instead influence subsequent phone lines through the reader's causal attention.
Each line vector is repeated across the frames corresponding to its duration and summed with an MLP encoding six features of the frame's relative position within the line.
The prediction head comprises eight pre-norm blocks of width 768 with 12 attention heads.
Each block consists of bidirectional attention with rotary position embeddings~\citep{su24_rope}, a Conformer-style convolution module~\citep{gulati20_conformer} using a gated linear unit~\citep{dauphin17_glu} and a depthwise convolution of kernel size 7, and a feed-forward layer with an expansion factor of 4.
The output layer applies layer normalization followed by a linear projection to the 100 mel bands in per-band normalized units.
In total, the fine-tuned portion of the reader contains 1.88B parameters, its frozen embedding tables contain 2.75B, and the downstream layers comprise 74.0M.

\textbf{Training.}
The training \stext{} comes from the same encoder, with the \texttt{@voice} and \texttt{@phone} lines taken from another recording of the same speaker with probability 0.5 for the utterances with a speaker label, and with the \texttt{@phone} lines dropped with probability 0.3.
Each example is a random window of whole lines of at most 1,000 frames, with the header kept.
The loss is an $\ell_1$ distance on the log-mel spectrogram, weighted 1 below 8\,kHz and 0.1 above.
We use AdamW~\citep{loshchilov19_adamw} with $\beta = (0.9, 0.98)$ and weight decay 0.01, learning rates of $2\times10^{-5}$ for the reader and $3\times10^{-4}$ for the new modules, 1,000 warm-up steps and a cosine decay to 10\%, gradient clipping at 1.0 and bf16 autocast.
A step holds about 522\,s of audio, and 91,600 steps make 7.46 epochs, which take 25.2 hours on 64 H200 GPUs.
We keep the final checkpoint.

\textbf{Vocoder.}
We fine-tune BigVGAN-v2~\citep{lee22_bigvgan} with its original losses and discriminators for 40,000 steps of 32 segments of 256 frames, at a learning rate of $2\times10^{-5}$, on the regression outputs of the decoder for 100,001 training utterances paired with their original audio, and keep the checkpoint with the best UTMOS~\citep{saeki22_utmos} on a development set (step 34,000).

\section{Prompts given to the LLMs}
\label{sec:app_docs}
\textbf{The syntax definition} (7.8\,kB, 2,544 DeepSeek-V4 tokens) explains what \stext{} is, lists every field the encoder writes with its typical range over the \stext{} of 3,000 training utterances, states the timing and validity rules and how to read \stext{}, and ends with a checklist of validity rules, such as the order of the lines, the exact keys, 17 values per spectrum, durations on the 10.667\,ms grid, and no pitch on pauses or voiceless phones.
It was written by a separate LLM session that saw only the parser and encoder code and the measured ranges, and a scan confirmed that no text was carried over from earlier versions of the definition.

\textbf{The decoder sheet} reports how the decoder responds to each kind of change.
We applied 138 programmatic edits, which change one field at a time by several sizes, remove fields, edit content, or add lines, to the \stext{} of 236 held-out clips (116 from LibriTTS-R test-clean and 12 from each of the other ten test sets), decoded each edited \stext{}, encoded the result again and compared it with the decoding of the unedited \stext{}.
The sheet reports, for each edit, the median ratio between the change measured on the decoded audio and the change written, with a bootstrap interval, together with its effect on naturalness, word error rate and speaker similarity, and it groups the results by the measured property of the audio.
It deliberately contains no advice, no goals and no mention of any task or benchmark, and its numbers are rendered from the calibration data rather than written by hand.

\textbf{Skills and examples.}
A skill is a short text that an LLM writer 
writes for one task and one target LLM, in sessions that never see benchmark items.
In each round, the writer studies the target LLM's attempts on learning examples together with their measured outcomes and proposes revised skills.
A candidate replaces the current skill only if, on held-out validation examples, it significantly improves one metric while the others stay within their noise, and learning stops after two rounds without an accepted candidate, or after ten rounds.
The learning signals are open models and measurements, never the benchmark's judge.
Voice cloning uses word error rate, speaker similarity and UTMOS, and editing uses the benchmark's word checks, a speaker-similarity threshold for speaker edits, and open audio LLMs that judge emotion, style and paralinguistic edits.
The voice-cloning skill and the SpeechEditBench skills for content, speaker, emotion, style and paralinguistic edits were learned with DeepSeek-V4-Pro on pools of speech from outside the benchmarks.
On further unseen pool examples, every frozen editing skill improves on the decoder-sheet setting, for example from 18.3 to 45.0\% on speaker edits and from 41.1 to 81.6\% on paralinguistic edits.
A compositional edit receives the skills of those of its parts that have one, and GPT-6 Astra's skill run covers only the 87 compositional items without an acoustic part.
Examples follow the syntax definition, and the decoder sheet when it is included, under an \texttt{\# Examples} heading, each with its \stext{}, its question and its correct response.

\textbf{Prompt.}
Every request uses the same system message and layout.
The user message holds the syntax definition, the decoder sheet and a skill when they are included, then the \stext{} of one or more recordings between payload markers, then the task, which is the benchmark's instruction followed by the required answer format.
The prompts refer to \stext{} as a payload or a score.
\stext{} that fails validation gets one repair turn with the validator's messages, and \stext{} that is still invalid is decoded as 0.5\,s of silence, which counts as a failure.
\begin{promptbox}{System message}
\footnotesize
You read and write speech as plain text. A speech payload is a text description of a recording, written in the syntax defined by the document you are given; a decoder turns payloads into audio. You cannot listen to audio: work only with the text and follow the syntax exactly.
The documents give you information to use, not rules that limit you: the syntax definition and, when included, measurements of how this decoder renders scores and skills for this task. Use them together with your own knowledge and reasoning to do what the task asks as well as you can.
\end{promptbox}

\section{Baselines}
\label{sec:app_baselines}
\textbf{MMAU test-mini.}
Table~\ref{tab:mmau} includes our runs of seven open audio LLMs that hear the recordings themselves, namely Qwen3-Omni-30B-A3B Instruct and Thinking~\citep{xu25_qwen3omni}, MOSS-Audio-8B Instruct and Thinking~\citep{yang26_mossaudio}, Audio Flamingo Next and Audio Flamingo Next-Think~\citep{ghosh26_afnext}, and Step-Audio-R1.1~\citep{stepfun26_stepaudior11,tian25_stepaudior1}.

\textbf{SpeechEditBench.}
The prior systems in Table~\ref{tab:editing} are Gemini-Live~\citep{comanici25_gemini25}, GPT-Realtime~\citep{openai25_gptrealtime}, Qwen3-Omni~\citep{xu25_qwen3omni}, Ming-UniAudio~\citep{yan25_minguniaudio}, Step-Audio-EditX~\citep{yan25_stepaudioeditx}, Kimi-Audio~\citep{kimiteam25_kimiaudio}, MiMo-Audio~\citep{xiaomi25_mimoaudio} and GLM-4-Voice~\citep{zeng24_glm4voice}, together with the task-specific systems that \citet{zhang26_speecheditbench} use as references.

\textbf{Seed-TTS-eval.}
The zero-shot TTS systems in Table~\ref{tab:voice_cloning} are Qwen3-TTS~\citep{hu26_qwen3tts}, OmniVoice~\citep{zhu26_omnivoice}, CosyVoice~3~\citep{du25_cosyvoice3}, VoxCPM~\citep{zhou25_voxcpm}, IndexTTS2~\citep{zhou26_indextts2}, F5-TTS~\citep{chen24_f5tts}, ZipVoice~\citep{zhu25_zipvoice} and MaskGCT~\citep{wang25_maskgct}, with the results that \citet{zhu26_omnivoice} report for the English test set.

\section{Multi-turn feedback speech editing}
\label{sec:app_mfse}
\subsection{Pitch}
\label{sec:app_mfse_pitch}
\textbf{Set.}
We drew the utterances from LibriTTS-R test-clean and test-other, keeping clips of 3 to 6\,s with 6 to 16 recognized words that no earlier experiment of this project used, and removed clips whose pitch tracks showed octave jumps or disagreed between Harvest and Praat.
A clip entered the set only if both its unedited decoding and a clean programmatic edit to the target kept every word and landed within 0.5 semitones of the intended pitch.
The final set has 50 utterances from 36 speakers (25 with a female and 25 with a male pitch range, 3.0 to 5.9\,s), each used for both tracks.
Targets lie 3 to 7 semitones (whole utterance) or 4 to 8 semitones (one word) above or below the original, half up and half down, within 70 to 400\,Hz.

\textbf{Listener.}
Pitch is the median F0 of the voiced frames, measured with WORLD Harvest~\citep{morise17_harvest} on the decoded audio, of the whole utterance or of the target word.
The first turn names only the direction of the change.
Every later turn compares the latest attempt with the target and with earlier attempts and never gives a number, using the size words ``just slightly'' (1 to 2 semitones away), ``a little'' (2 to 3.5), ``quite a bit'' (3.5 to 5.5) and ``a lot'' (more).
It reports when an attempt changed nothing, went the wrong way, overshot, or did not go far enough, and it bounds the next attempt by earlier ones, for example by asking for a pitch higher than attempt 1 or between two earlier attempts.
The listener also complains when words are lost, when the rest of the utterance moved in a one-word edit, or when the speech sounds unnatural, and paraphrases are seeded so that every LLM in the same state reads the same words.
Table~\ref{tab:mfse_listener} summarizes how the listener turns these measurements into a reply.

\begin{table}[t]
\centering
\caption{\textbf{How the listener replies to attempt $k$.} The checks run from top to bottom. The error $e$ is the distance of the measured pitch or level from the target, in semitones or decibels, $\tau$ is 1 semitone or 1.5\,dB, and $\delta$, the smallest change the listener hears, is 0.3 semitones or 0.5\,dB. Replies are shown for a pitch that should go up, with ``a little'' standing for any size word.}
\label{tab:mfse_listener}
\footnotesize
\begin{tabular}{@{}>{\raggedright\arraybackslash}p{0.36\linewidth}>{\raggedright\arraybackslash}p{0.60\linewidth}@{}}
\toprule
Condition on attempt $k$ & Reply \\
\midrule
\tblock{2}{Stop and repeat the previous request} \\
Cannot be decoded or has no voice & ``I couldn't play attempt $k$. Please try again.'' \\
One-word edit whose word cannot be found & ``I can't find the word `$w$' in attempt $k$. Keep the words as in the original.'' \\
\tblock{2}{Accept} \\
$|e| \le \tau$, the rest of a one-word edit within $\tau$, the same words heard, UTMOS at least the bar & ``That's it, thank you!'' \\
\tblock{2}{Pitch off ($|e| > \tau$), first matching case} \\
The previous reply found the pitch right & ``Now the pitch is off, too low. Raise it a little; attempt 2 was right.'' \\
Changed by less than $\delta$ since the last attempt & ``I can't hear any difference from attempt 2. It still needs to be a little higher.'' \\
Moved against the requested direction & ``That went the wrong way: it's lower than attempt 2 now. It needs to be a little higher.'' \\
Crossed the target & ``Now it's too high. Lower it a little, but keep it higher than attempt 1.'' \\
Otherwise & ``Still too low. Raise it a little more.'' \\
\tblock{2}{Added to the case} \\
Attempts lie on both sides of the target & ``It should be somewhere between attempt 1 and attempt 3.'' \\
An earlier attempt was closer by more than $\delta$ & ``Attempt 2 was closer.'' \\
\tblock{2}{Complaints, appended in this order} \\
The rest of a one-word edit moved by more than $\tau$ & ``Also, only `$w$' should change: the rest of the sentence sounds higher than the original now.'' \\
Whisper misses or adds words & ``Some words sound wrong now: I can't make out `$x$'. Keep the words as in the original.'' \\
UTMOS below the bar & ``It also sounds less natural now. Attempt 2 sounded more natural.'' \\
Pitch right, but a complaint applies & The reply opens with ``The pitch is right now, but''. \\
\bottomrule
\end{tabular}
\end{table}

\textbf{Acceptance and controls.}
An attempt is accepted when its pitch is within one semitone of the target, for one-word edits the rest stays within one semitone of the original, Whisper-large-v3 hears every word that it heard in the original, and UTMOS is at least the UTMOS of the clean edit to the target minus 0.3.
The rule-based reference is a program that receives the same feedback as structured fields, knows the ranges of the size words and moves to the middle of the remaining interval, but ignores complaints about words and naturalness.
In the one-turn control, DeepSeek-V4-Pro is told the target median F0 in Hz and gets a single attempt.
A dialogue ends at the first accepted attempt or after 8 attempts, and each LLM runs every utterance of both tracks with 3 sampling seeds, given the syntax definition and the decoder sheet.

\textbf{Failures.}
Of the 1,200 LLM dialogues, 11 failed, and most failures trace back to measurement rather than editing, namely Whisper mishearing a word at the right pitch, octave errors of the pitch tracker on single words, and one utterance whose naturalness stayed just below the bar at the right pitch.
A second pitch tracker (Praat~\citep{boersma01_praat}) confirms 90.5\% and 88.4\% of the accepted attempts of DeepSeek-V4-Pro on the two tracks.

\subsection{Loudness}
\label{sec:app_mfse_loudness}

\begin{figure}[t]
\centering
\includegraphics[width=\textwidth]{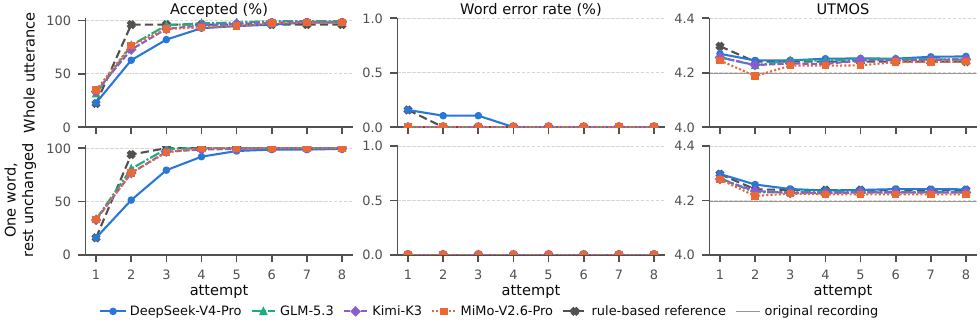}
\caption{\textbf{LLMs also reach a hidden loudness target from relative feedback alone.} Share of the 150 dialogues per LLM (50 utterances, 3 sampling seeds) accepted by each attempt (left), and the word error rate and UTMOS of the edits after each attempt (middle and right), when changing the loudness of the whole utterance (top) or of one word while keeping the rest unchanged (bottom). An accepted dialogue keeps its accepted edit. The rule-based reference is as in Fig.~\ref{fig:mfse}, and no one-turn control was run. The solid gray level is the UTMOS of the original recordings, which are presented 12\,dB quieter.}
\label{fig:mfse_loudness}
\end{figure}

\textbf{Task and set.}
A second round repeats the task with loudness in place of pitch, using the same four LLMs, documents, decoder and sampling seeds.
The LLM changes the level of the whole utterance or of one named word, and the target lies 4.5 to 10.5\,dB above or below the start, half louder and half quieter.
Level is the K-weighted mean power over the speech frames of the span, following ITU-R BS.1770~\citep{itur23_bs1770} without gating.
Because LibriTTS-R is peak-normalized and the vocoder clips at full scale, every recording is presented 12\,dB quieter, and the LLM receives the \stext{} that the encoder writes for this quieter recording.
The set keeps 41 of the 50 utterances of the pitch round and replaces the other 9, whose unedited decoding lost a word or missed the level of the recording, or whose target no clean edit reached.

\textbf{Listener and acceptance.}
The listener follows the rules of the pitch round (Table~\ref{tab:mfse_listener}) with decibels in place of semitones, using its four size words for 1.5 to 3, 3 to 5, 5 to 8 and more than 8\,dB.
Targets are set relative to the unedited decoding, which is 0.5\,dB quieter than the recording (median).
An attempt is accepted when its level is within 1.5\,dB of the target, for one-word edits the rest stays within 1.5\,dB of the start, Whisper-large-v3 hears every word, and UTMOS is at least that of a clean edit to the target minus 0.3.

\textbf{Results.}
Every LLM reaches the target in 98.0 to 99.3\% of the whole-utterance dialogues and in 99.3 to 100\% of the one-word dialogues, after 1.9 to 2.7 attempts on average (Fig.~\ref{fig:mfse_loudness}).
As for pitch, GLM-5.3, Kimi-K3 and MiMo-V2.6-Pro need about two attempts, whereas DeepSeek-V4-Pro steps short of the named distance and needs about half an attempt more.
On the 41 utterances shared with the pitch round, every LLM succeeds as often as for pitch to within one point.
The rule-based reference reaches 96 and 100\%, so on loudness it does about as well as the LLMs.

\textbf{Side effects.}
The LLMs rewrite the loudness values of the target phones and leave pitch, formants and durations untouched in at least 97\% of the attempts, although in whole-utterance edits they also change the typical levels in the header in 25 to 44\% of the attempts.
At the final attempt, the word error rate is 0\% for every LLM, UTMOS is 4.22 to 4.26 against 4.32 for the unedited decoding, the rest of a one-word edit moves by 0.07 to 0.08\,dB, and the pitch moves by at most 0.06 semitones.

\textbf{Failures and measurement.}
Of the 1,200 LLM dialogues, 10 failed.
Nine of them are quieter whole-utterance targets that the LLM reached at the right level but below the naturalness bar, because it also lowered the typical levels in the header.
When the 165 attempts that reached the right level of a quieter whole-utterance target with edited header lines are decoded again with the original header lines, their UTMOS rises by 0.18 (median), and the share below the bar falls from 49\% to 10\%.
The tenth is a word whose measured level stayed within 1.6\,dB while the LLM lowered it in writing by 5 to 14\,dB.
The K-weighted level also understates quieter edits of single words, because the frames at the edges of a short span carry its unchanged neighbors.
A mel-spectrogram level therefore confirms 93 to 97\% of the accepted whole-utterance attempts but only 73 to 79\% of the accepted one-word attempts.

\section{Phone Recovery}
\label{sec:app_phoneid}
\textbf{Set.}
The 1,000 utterances (489 from LibriTTS-R test-clean and 511 from test-other, 2 to 10\,s, 69 speakers) were chosen greedily to flatten the distribution of phones, so that the most frequent symbol occurs 29.8 times as often as the rarest instead of 153.8 times in a random draw of the same size, and every symbol occurs at least 99 times.
Utterances shown to an LLM in any earlier experiment were excluded.

\textbf{Masking and answers.}
Every phone symbol is replaced by a placeholder \texttt{?1} to \texttt{?N} in time order, pauses stay visible and are not scored, and the word comments and the \texttt{@phone} lines are removed, while durations and every other field stay as encoded.
The LLM answers one symbol per placeholder from a list of the 52 symbols of the syntax.
We score the exact symbol and, on the 45,790 lines whose symbol belongs to one of 40 broader classes, the class, which merges near-identical vowels such as the schwa-like symbols.
The reference symbols are the labels of the encoder's phone recognizer, and 89\% of the lines agree with the dictionary pronunciation of their recognized word.

\textbf{Phonetic features.}
On the 52-symbol answers, the share of phones whose vowel or consonant status is right is 74.5\%, 79.3\% and 89.9\% for DeepSeek-V4-Pro, MiMo-V2.6-Pro and GPT-6 Astra, the share with the right manner of articulation 60.2\%, 64.9\% and 75.4\%, the right voicing 64.5\%, 69.0\% and 83.1\%, and the right place of articulation only 39.6\%, 45.7\% and 61.2\%.

\section{Reasoning traces}
\label{sec:app_traces}
We reproduce the reasoning behind the answers of Fig.~\ref{fig:traces} as the vLLM server of the LLM returned it, without any edit.
Trace (a) is complete, and of trace (b), which runs to 65,109 characters because the skill has the LLM compute every value, we give the paragraphs that hold the excerpts, with [...] for the rest.
Each answer comes from a run of Sec.~\ref{sec:evaluation}, in the setting named in its title, and follows the trace.
The traces call \stext{} a payload or a score, as the prompts do (Appendix~\ref{sec:app_docs}), and refer to the decoder sheet as the calibration document.

\begin{promptbox}{Fig.~\ref{fig:traces}a, editing. DeepSeek-V4-Pro with the decoder sheet on SpeechEditBench, \emph{Emphasize the word ``black''.}}
{\ttfamily\scriptsize\setlength{\parskip}{0pt}\setlength{\parindent}{0pt}\raggedright
We are asked to modify the given speech score payload to emphasize the word \textquotedbl{}black\textquotedbl{}. We need to interpret \textquotedbl{}emphasize\textquotedbl{} in terms of the speech score parameters. Emphasis typically involves making a word louder, perhaps with higher pitch, longer duration, or other changes. According to the syntax document, we can adjust various fields on the phone lines for that word. From the decoder calibration document, we see that loudness (L), duration (\textless{}ms\textgreater{}), and pitch (f0) changes are effective at changing emphasis. However, we must adhere to the syntax and limits.\par
\smallskip
First, locate the word \textquotedbl{}black\textquotedbl{} in the payload. Scanning the phone lines with comments:\par
\smallskip
\textasciigrave{}\textasciigrave{}\textasciigrave{}\par
54 b L=39~ \# black\par
85 l f0=196\textgreater{}211 L=57 F=470\textgreater{}770,1100\textgreater{}1310,3150 F4=3830\par
96 \ae{} f0=209\textgreater{}244 L=64 F=910\textgreater{}1020,1500\textgreater{}1690,2570 F4=3540\par
139 k L=42\par
\textasciigrave{}\textasciigrave{}\textasciigrave{}\par
\smallskip
So \textquotedbl{}black\textquotedbl{} consists of phones: b (54 ms), l (85 ms), \ae{} (96 ms), k (139 ms). Note: the word \textquotedbl{}black\textquotedbl{} is not commented on each line, only on the first phone line (b). The following lines are part of the same word until a pause or another comment. So we\textquotesingle{}ll modify these lines.\par
\smallskip
Emphasis: likely increase loudness (L) and maybe pitch (f0) and duration. The calibration document shows that increasing L by 6 dB on a word gives full g=100 for L change, and naturalness might be affected at +15 dB. For duration, increasing by $\times$1.25 gives 96\% full on \textless{}ms\textgreater{} change. Pitch: raising f0 by 4 st on a word gives 96\% full. We can combine these, but must ensure values stay within limits and are realistic. Also, vowels can have formant changes, but that might not be needed. Since emphasis is often achieved by increasing loudness and pitch, and perhaps duration.\par
\smallskip
Let\textquotesingle{}s decide: increase L by 6 dB for all phones in \textquotedbl{}black\textquotedbl{}? But note: b, l, \ae{}, k have different baseline L. We can add 6 dB to each L, but L must be between -{}50 and 200 dB. Current L: b 39, l 57, \ae{} 64, k 42. Adding 6 dB gives: b 45, l 63, \ae{} 70, k 48. All within limits. Also increase f0: b is voiceless plosive? b is a voiced plosive, so f0 may be present? In the payload, b has no f0, but other voiced phones have f0. In the calibration, f0 is dropped on voiceless phones, but b is voiced. However, in the original payload, the b in \textquotedbl{}black\textquotedbl{} doesn\textquotesingle{}t have f0. We could add f0, but the syntax says: \textquotedbl{}phone line: ... f0 (exact case) ... f0 is dropped on pauses and voiceless phones\textquotedbl{}. Wait, b is a voiced stop, so it can have f0. But it might be that during the closure, f0 might not be detectable. However, it\textquotesingle{}s acceptable to add f0, but we must be careful: the encoder writes f0 only when $\geq$50\% voiced frames. Since it\textquotesingle{}s a short plosive (54 ms), it might not have pitch. Adding f0 might make it sound unnatural. So maybe just increase L and duration slightly? But we can also increase pitch on the voiced phones: l and \ae{} have f0. We can raise their f0 values.\par
\smallskip
Alternatively, we could increase duration by about 25\% for each phone. That would make the word longer, adding emphasis. But we must keep total duration $\leq$ 120000 ms. That\textquotesingle{}s fine. Let\textquotesingle{}s increase each phone\textquotesingle{}s duration by multiplying by 1.25, rounding to nearest integer (since durations are integers $\approx$ k*10.667 ms, but we can set any integer). Original: b 54, l 85, \ae{} 96, k 139. 1.25x: 67.5 -{}\textgreater{} 68 (or 67? round to 68), l 106.25 -{}\textgreater{} 106, \ae{} 120, k 173.75 -{}\textgreater{} 174. That would change the overall timing, which might be part of emphasis. The calibration says increasing duration of a word by $\times$1.25 gives partial effect (73 [70,75]) so it does work.\par
\smallskip
We can also raise pitch on the voiced phones l and \ae{}. Increase f0 by maybe 4 semitones. Current f0 on l: 196\textgreater{}211 (start-{}196, end-{}211), on \ae{}: 209\textgreater{}244. Raise by factor of 2\textasciicircum{}(4/12) $\approx$ 1.26. New l: start 196*1.26$\approx$247, end 211*1.26$\approx$266. New \ae{}: start 209*1.26$\approx$263, end 244*1.26$\approx$307. But we must keep f0 between 50-{}500 Hz (parser limits). 247 and 266 are within; 263 and 307 are within. However, the f0 values on voiceless stops like b and k are not present. That\textquotesingle{}s fine.\par
\smallskip
We should also check if formant values need adjustment? Probably not, unless we want to change vocal effort, but emphasis can be done with just loudness and pitch.\par
\smallskip
We\textquotesingle{}ll apply: increase L by 6 dB on all phones of \textquotedbl{}black\textquotedbl{} (b, l, \ae{}, k). Increase duration by $\times$1.25 (round to nearest integer). Increase f0 by 4 semitones on l and \ae{} (b and k no f0). For consistency, we might also adjust the vowel\textquotesingle{}s F values? Not necessary, but if we change duration and pitch, formants might shift slightly? The decoder might adjust them if we only change these, but the calibration says if you change f0, it also moves F, F4, cog, and V slightly. So that might happen automatically. To avoid unintended effects, we just change the fields we want.\par
\smallskip
One consideration: increasing L by 6 dB: L is mean frame loudness in dB. For each phone, we add 6 to the current L. Ensure it doesn\textquotesingle{}t exceed 200. It won\textquotesingle{}t.\par
\smallskip
We should also consider the @phone table: these are medians over tokens. Changing these lines doesn\textquotesingle{}t require changing @phone entries, unless we want the synthesis to use those as reference? The @phone table gives typical values; the decoder might use them for something. Emphasizing a word doesn\textquotesingle{}t change the speaker\textquotesingle{}s typical phone; it\textquotesingle{}s a local variation. So we keep @phone as is.\par
\smallskip
Now, write the entire payload, replacing only the lines for \textquotedbl{}black\textquotedbl{}. Since durations change, the total duration increases, so the timestamps of later words shift? The syntax specifies that timestamps are computed implicitly by summing earlier durations. So if we change durations, all subsequent lines will start later. That\textquotesingle{}s fine; it will lengthen the recording slightly. We must ensure total duration still $\leq$ 120000 ms. It\textquotesingle{}s currently just a few seconds, so fine.\par
\smallskip
We\textquotesingle{}ll compute new durations:\par
-{} b: 54 -{}\textgreater{} round(54*1.25)=67.5 -{}\textgreater{} 68\par
-{} l: 85 -{}\textgreater{} 106.25 -{}\textgreater{} 106\par
-{} \ae{}: 96 -{}\textgreater{} 120\par
-{} k: 139 -{}\textgreater{} 173.75 -{}\textgreater{} 174\par
\smallskip
New L:\par
-{} b: 39 -{}\textgreater{} 45\par
-{} l: 57 -{}\textgreater{} 63\par
-{} \ae{}: 64 -{}\textgreater{} 70\par
-{} k: 42 -{}\textgreater{} 48\par
\smallskip
New f0 for l and \ae{}:\par
-{} l: 196\textgreater{}211 -{}\textgreater{} 247\textgreater{}266 (rounded)\par
-{} \ae{}: 209\textgreater{}244 -{}\textgreater{} 263\textgreater{}307\par
\smallskip
We must also ensure that f0 values are integers. Yes, use integers.\par
\smallskip
Check if any other fields like F need adjustment? Not required.\par
\smallskip
Now, we must leave the rest of the payload unchanged. Remember that comments on the first line of each word include the word. For \textquotedbl{}black\textquotedbl{}, it\textquotesingle{}s \textasciigrave{}\# black\textasciigrave{} on the b line. We keep that.\par
\smallskip
Write the entire payload from the first line to the last. Important: The payload starts with \textasciigrave{}\#SPEECHSCORE-{}L3 1\textasciigrave{} and includes all @voice, @phone, @floor, and the phone lines. We must preserve everything else exactly.\par
\smallskip
Let\textquotesingle{}s output the modified payload.\par
\smallskip
{\rmfamily\itshape Answer, the rows that differ from the input (before, then after)}\par
54 b L=39~ \# black\par
85 l f0=196\textgreater{}211 L=57 F=470\textgreater{}770,1100\textgreater{}1310,3150 F4=3830\par
96 \ae{} f0=209\textgreater{}244 L=64 F=910\textgreater{}1020,1500\textgreater{}1690,2570 F4=3540\par
139 k L=42\par
\smallskip
68 b L=45~ \# black\par
106 l f0=247\textgreater{}266 L=63 F=470\textgreater{}770,1100\textgreater{}1310,3150 F4=3830\par
120 \ae{} f0=263\textgreater{}307 L=70 F=910\textgreater{}1020,1500\textgreater{}1690,2570 F4=3540\par
174 k L=48\par
}
\end{promptbox}

\begin{promptbox}{Fig.~\ref{fig:traces}b, voice cloning (the paragraphs that hold the excerpts). DeepSeek-V4-Pro with the learned skill on Seed-TTS-eval, \emph{Say ``For her Friday nights and her French lessons were gone.'' in the reference voice.}}
{\ttfamily\scriptsize\setlength{\parskip}{0pt}\setlength{\parindent}{0pt}\raggedright
[...]\par
\smallskip
Reference header (copy exactly):\par
\textasciigrave{}\textasciigrave{}\textasciigrave{}\par
\#SPEECHSCORE-{}L3 1\par
@voice f0=85 range=69-{}141 tilt=-{}8 hnr=6 h1h2=-{}1 F4=3410 vtl=17.5 V=68,83,80,82,79,70,69,67,68,63,60,62,62,61,42,31,0\par
@phone \textipa{\textsci} V=76,82,82,85,77,66,66,67,74,68,63,66,63,62,49,40,2 F=510,1620,2540,3430 L=72 d=75\par
@phone \textipa{\textturnv} V=76,81,78,87,85,77,69,76,70,59,63,67,64,64,48,31,0 F=560,1090,2740,3290 L=74 d=69\par
@phone \ae{} V=81,85,75,78,77,68,65,64,71,71,58,57,60,56,45,34,1 F=480,1590,2420,3430 L=69 d=64\par
@phone \textipa{\textrhookschwa} V=77,84,80,84,74,69,69,76,77,65,52,50,59,54,40,35,0 F=510,1480,1820,3410 L=72 d=43\par
@phone i\textipa{\textlengthmark} V=75,85,89,75,65,53,53,50,52,62,71,73,72,59,54,54,13 F=310,2260,2760,3460 L=72 d=128\par
@phone i V=76,86,80,70,53,47,46,42,44,49,69,70,68,52,45,41,7 F=260,2320,2810,3470 L=68 d=75\par
@phone e\textipa{\textsci} V=75,83,78,85,72,63,60,58,59,71,72,70,69,63,50,42,4 F=480,1970,2520,3410 L=71 d=139\par
@phone a\textipa{\textsci} V=78,84,77,81,89,76,75,81,79,71,72,69,65,70,50,36,0 F=680,1420,2480,3310 L=76 d=80\par
@phone \textipa{\textscripta}\textipa{\textlengthmark}\textipa{\textturnr} V=72,82,79,81,86,78,83,78,69,67,58,60,61,61,33,32,0 F=740,1120,2120,3240 L=75 d=107\par
@phone n V=77,83,72,73,62,61,59,60,60,57,61,61,53,47,36,25,0 L=65 d=53\par
@phone t V=71,70,65,67,58,57,55,52,61,59,56,58,56,48,47,44,3 L=58 d=43\par
@phone d V=74,83,77,80,64,58,58,55,61,59,59,62,62,56,48,40,4 L=65 d=43\par
@phone s V=59,64,63,60,52,48,49,48,50,51,51,52,56,66,74,69,21 cog=5370 L=62 d=117\par
@phone l V=73,80,77,79,75,73,68,52,43,39,44,56,56,52,39,37,0 F=450,850,2880,3280 L=69 d=91\par
@phone \textipa{\textturnr} V=78,86,79,85,87,73,75,81,83,79,57,54,62,63,40,27,0 F=610,1420,1770,3400 L=76 d=43\par
@phone \dh{} V=78,87,81,72,63,55,57,57,62,56,52,58,56,45,42,38,6 cog=2120 L=66 d=117\par
@phone z V=76,77,71,73,62,56,54,54,64,59,52,53,60,67,65,63,14 cog=4480 L=64 d=64\par
@phone k V=69,68,65,67,63,55,52,56,57,55,58,54,52,52,43,38,2 L=55 d=59\par
@phone p V=71,71,67,73,58,55,52,58,57,54,53,47,48,44,37,26,0 L=55 d=96\par
@phone b V=71,74,68,74,67,62,60,56,55,45,47,52,47,46,40,32,0 L=54 d=75\par
@phone \textipa{\textesh} V=62,63,56,52,46,45,46,48,52,62,70,77,78,72,66,67,13 cog=3720 L=65 d=128\par
@phone d\textipa{\textyogh} V=71,77,73,73,65,59,59,67,72,56,56,60,65,64,61,59,10 cog=3360 L=65 d=160\par
@floor 55,48,42,41,37,31,27,26,27,26,27,25,28,23,18,10,0\par
\textasciigrave{}\textasciigrave{}\textasciigrave{}\par
\smallskip
[...]\par
\smallskip
First compute each ratio:\par
\textipa{\textsci}: 75/63 = 1.1905\par
\textipa{\textturnv}: 69/64 = 1.0781\par
\ae{}: 64/81 = 0.7901\par
\textipa{\textrhookschwa}: 43/78 = 0.5513\par
i\textipa{\textlengthmark}: 128/87 = 1.4713\par
i: 75/84 = 0.8929\par
e\textipa{\textsci}: 139/102 = 1.3627\par
a\textipa{\textsci}: 80/110 = 0.7273\par
\textipa{\textscripta}\textipa{\textlengthmark}\textipa{\textturnr}: 107/118 = 0.9068\par
n: 53/71 = 0.7465\par
t: 43/70 = 0.6143\par
d: 43/65 = 0.6615\par
s: 117/93 = 1.2581\par
l: 91/75 = 1.2133\par
\textipa{\textturnr}: 43/60 = 0.7167\par
\dh{}: 117/46 = 2.5435 (wow)\par
z: 64/89 = 0.7191\par
k: 59/77 = 0.7662\par
p: 96/74 = 1.2973\par
b: 75/60 = 1.25\par
\textipa{\textesh}: 128/88 = 1.4545\par
d\textipa{\textyogh}: 160/86 = 1.8605\par
\smallskip
[...]\par
\smallskip
So sum of ln = 0.2984. Average = 0.2984 / 23 = 0.01297. Then r\_d = exp(0.01297) = 1.0131. Approximately 1.013. We\textquotesingle{}ll use more precision later if needed. So r\_d $\approx$ 1.013.\par
\smallskip
[...]\par
\smallskip
Now M, lo, hi from @voice: f0=85, range=69-{}141. So median f0 = 85. lo=69, hi=141. Multiply by 0.97: M = 85 * 0.97 = 82.45 $\rightarrow$ round to whole? The rule says \textquotedbl{}whole Hz\textquotedbl{} at the end of Step 5. So we\textquotesingle{}ll round to nearest whole Hz. M = round(82.45) = 82. lo = 69 * 0.97 = 66.93 $\rightarrow$ round to 67. hi = 141 * 0.97 = 136.77 $\rightarrow$ round to 137. So lo=67, hi=137. Top A = (M + hi)/2 = (82 + 137)/2 = 219/2 = 109.5 $\rightarrow$ round to 110? \textquotedbl{}whole Hz\textquotedbl{} again: (M+hi)/2 whole. So A = round(109.5) = 110. Bottom Z = lo = 67 (whole). So Z = 67. E = M * 0.79 = 82 * 0.79 = 64.78 $\rightarrow$ round to 65? Or maybe keep as integer? 82*0.79=64.78, round to 65. So E = 65.\par
\smallskip
[...]\par
\smallskip
Let\textquotesingle{}s go through the phones step by step, computing f0 values. Before the first phone, there\textquotesingle{}s the initial pause (85 \_), which has no f0. So the first word \textquotedbl{}For\textquotedbl{} starts with f (fricative). f does not have f0? Check Step 7 fields: f \textipa{\texttheta} s z \textipa{\textesh} t\textipa{\textesh} get L cog, no f0. So f does not get f0. So the first f0-{}bearing phone of \textquotedbl{}For\textquotedbl{} is the vowel \textipa{\textopeno}\textipa{\textlengthmark}\textipa{\textturnr}. So it starts at the word\textquotesingle{}s level (word1 is function word, P1=110) with no glide needed because the previous f0-{}bearing phone? Actually, the previous phone is f, no f0, so no glide. So \textipa{\textopeno}\textipa{\textlengthmark}\textipa{\textturnr} starts at 110, and falls to 0.92*110 = 101.2 $\rightarrow$ whole Hz: 101. So f0=110\textgreater{}101.\par
\smallskip
[...]\par
\smallskip
1. f (For): pop=74, fricative, mid, next=-{} $\rightarrow$ mult=0.96. d = 74 * 1.05352 * 0.96 = 74 * 1.01138 = 74.84 $\rightarrow$ 75 ms.\par
2. \textipa{\textopeno}\textipa{\textlengthmark}\textipa{\textturnr}: pop=105, vowel f, wf, next=-{} $\rightarrow$ mult=0.94. d = 105 * 1.05352 * 0.94 = 105 * 0.99031 = 103.98 $\rightarrow$ 104 ms.\par
3. h: pop=58, fricative, mid, next=-{} $\rightarrow$ mult=0.96. d = 58 * 1.05352 * 0.96 = 58 * 1.01138 = 58.66 $\rightarrow$ 59 ms.\par
4. \textipa{\textrhookschwa}: pop=78, vowel f, wf, next=-{} $\rightarrow$ mult=0.94. d = 78 * 1.05352 * 0.94 = 78 * 0.99031 = 77.24 $\rightarrow$ 77 ms.\par
5. f (Fri): pop=74, fricative, mid, next=+ $\rightarrow$ mult=0.98. d = 74 * 1.05352 * 0.98 = 74 * 1.03245 = 76.40 $\rightarrow$ 76 ms.\par
6. \textipa{\textturnr}: pop=60, sonorant, mid, next=-{} $\rightarrow$ mult=0.93. d = 60 * 1.05352 * 0.93 = 60 * 0.97977 = 58.79 $\rightarrow$ 59 ms.\par
7. a\textipa{\textsci} (stress 1, mid, next=+): vowel 1, mid, next=+ $\rightarrow$ mult=1.02. d = 110 * 1.05352 * 1.02 = 110 * 1.07459 = 118.20 $\rightarrow$ 118 ms.\par
8. \textipa{\textfishhookr}: pop=66, stop, mid, next=-{} $\rightarrow$ mult=0.95. d = 66 * 1.05352 * 0.95 = 66 * 1.00084 = 66.06 $\rightarrow$ 66 ms.\par
9. e\textipa{\textsci} (stress 0, wf, next=+): vowel 0, wf, next=+ $\rightarrow$ mult=0.97. d = 102 * 1.05352 * 0.97 = 102 * 1.02191 = 104.23 $\rightarrow$ 104 ms.\par
10. n: pop=71, sonorant, mid, next=-{} $\rightarrow$ mult=0.93. d = 71 * 1.05352 * 0.93 = 71 * 0.97977 = 69.56 $\rightarrow$ 70 ms.\par
11. a\textipa{\textsci} (stress 1, mid, next=-{}): vowel 1, mid, next=-{} $\rightarrow$ mult=0.99. d = 110 * 1.05352 * 0.99 = 110 * 1.04298 = 114.73 $\rightarrow$ 115 ms.\par
12. t: pop=70, stop, mid, next=-{} $\rightarrow$ mult=0.95. d = 70 * 1.05352 * 0.95 = 70 * 1.00084 = 70.06 $\rightarrow$ 70 ms.\par
13. s: pop=93, fricative, wf, next=-{} $\rightarrow$ mult=0.93. d = 93 * 1.05352 * 0.93 = 93 * 0.97977 = 91.12 $\rightarrow$ 91 ms.\par
14. \ae{} (vowel f, mid, next=+): vowel f, mid, next=+ $\rightarrow$ mult=0.85? Wait, Table 3: vowel f, mid: next -{} 0.87, next + 0.85. So mult=0.85. d = 81 * 1.05352 * 0.85 = 81 * 0.89549 = 72.53 $\rightarrow$ 73 ms.\par
15. n (and): sonorant, mid, next=+ $\rightarrow$ mult=0.86. d = 71 * 1.05352 * 0.86 = 71 * 0.90603 = 64.33 $\rightarrow$ 64 ms.\par
16. d: pop=65, stop, wf, next=-{} $\rightarrow$ mult=0.95 (stop, wf, next -{}). Table: stop wf: -{} 0.95, + 1.02. So mult=0.95. d = 65 * 1.05352 * 0.95 = 65 * 1.00084 = 65.05 $\rightarrow$ 65 ms.\par
17. h: pop=58, fricative, mid, next=-{} $\rightarrow$ mult=0.96. d = 58 * 1.05352 * 0.96 = 58 * 1.01138 = 58.66 $\rightarrow$ 59 ms.\par
18. \textipa{\textrhookschwa}: vowel f, wf, next=-{} $\rightarrow$ mult=0.94. d = 78 * 1.05352 * 0.94 = 78 * 0.99031 = 77.24 $\rightarrow$ 77 ms.\par
19. f (French): fricative, mid, next=+ $\rightarrow$ mult=0.98. d = 74 * 1.05352 * 0.98 = 74 * 1.03245 = 76.40 $\rightarrow$ 76 ms.\par
20. \textipa{\textturnr}: sonorant, mid, next=-{} $\rightarrow$ mult=0.93. d = 60 * 1.05352 * 0.93 = 60 * 0.97977 = 58.79 $\rightarrow$ 59 ms.\par
21. \textipa{\textepsilon} (stress 1, mid, next=+): vowel 1, mid, next=+ $\rightarrow$ mult=1.02. d = 77 * 1.05352 * 1.02 = 77 * 1.07459 = 82.74 $\rightarrow$ 83 ms.\par
22. n: sonorant, mid, next=-{} $\rightarrow$ mult=0.93. d = 71 * 1.05352 * 0.93 = 71 * 0.97977 = 69.56 $\rightarrow$ 70 ms.\par
23. t\textipa{\textesh}: fricative, wf, next=+ $\rightarrow$ mult=0.99 (fricative, wf, next +). d = 95 * 1.05352 * 0.99 = 95 * 1.04298 = 99.08 $\rightarrow$ 99 ms.\par
24. l: sonorant, mid, next=-{} $\rightarrow$ mult=0.93. d = 75 * 1.05352 * 0.93 = 75 * 0.97977 = 73.48 $\rightarrow$ 73 ms.\par
25. \textipa{\textepsilon} (stress 1, mid, next=-{}): vowel 1, mid, next=-{} $\rightarrow$ mult=0.99. d = 77 * 1.05352 * 0.99 = 77 * 1.04298 = 80.31 $\rightarrow$ 80 ms.\par
26. s: fricative, mid, next=-{} $\rightarrow$ mult=0.96. d = 93 * 1.05352 * 0.96 = 93 * 1.01138 = 94.06 $\rightarrow$ 94 ms.\par
27. \textipa{\textschwa} (stress 0, mid, next=+): vowel 0, mid, next=+ $\rightarrow$ mult=0.86. d = 61 * 1.05352 * 0.86 = 61 * 0.90603 = 55.27 $\rightarrow$ 55 ms.\par
28. n: sonorant, mid, next=+ $\rightarrow$ mult=0.86. d = 71 * 1.05352 * 0.86 = 71 * 0.90603 = 64.33 $\rightarrow$ 64 ms.\par
29. z: fricative, wf, next=+ $\rightarrow$ mult=0.99. d = 89 * 1.05352 * 0.99 = 89 * 1.04298 = 92.83 $\rightarrow$ 93 ms.\par
30. w: sonorant, mid, next=-{} $\rightarrow$ mult=0.93. d = 61 * 1.05352 * 0.93 = 61 * 0.97977 = 59.77 $\rightarrow$ 60 ms.\par
31. \textipa{\textrevepsilon}\textipa{\textlengthmark} (vowel f, wf, next=+): vowel f, wf, next=+ $\rightarrow$ mult=0.93? Table: vowel f, wf: -{} 0.94, + 0.93. So mult=0.93. d = 94 * 1.05352 * 0.93 = 94 * 0.97977 = 92.10 $\rightarrow$ 92 ms.\par
32. \textipa{\textscriptg}: stop, utt, next=-{} $\rightarrow$ stop utt: -{} 1.35, + 1.54. mult=1.35. d = 72 * 1.05352 * 1.35 = 72 * 1.42225 = 102.40 $\rightarrow$ 102 ms.\par
33. \textipa{\textopeno} (stress 1, utt, next=+): vowel 1, utt, next=+ $\rightarrow$ mult=1.46. d = 92 (\textipa{\textopeno}\textipa{\textlengthmark} pop) * 1.05352 * 1.46 = 92 * 1.53814 = 141.51 $\rightarrow$ 142 ms.\par
34. n: sonorant, utt, next=-{} $\rightarrow$ utt sonorant: -{} 1.47, + 1.76. mult=1.47. d = 71 * 1.05352 * 1.47 = 71 * 1.54867 = 109.96 $\rightarrow$ 110 ms.\par
\smallskip
[...]\par
\smallskip
{\rmfamily\itshape Answer, the phone lines (the header lines repeat those of the reference)}\par
85 \_\par
75 f L=56 cog=2980~ \# for\par
104 \textipa{\textopeno}\textipa{\textlengthmark}\textipa{\textturnr} f0=110\textgreater{}101 L=73\par
59 h f0=101\textgreater{}105 L=64~ \# her\par
77 \textipa{\textrhookschwa} f0=105\textgreater{}97 L=70\par
76 f L=56 cog=2980~ \# friday\par
59 \textipa{\textturnr} f0=97\textgreater{}110 L=72\par
118 a\textipa{\textsci} f0=110\textgreater{}106 L=76\par
66 \textipa{\textfishhookr} f0=106\textgreater{}106 L=69\par
104 e\textipa{\textsci} f0=106\textgreater{}98 L=74\par
70 n f0=98\textgreater{}106 L=69~ \# nights\par
115 a\textipa{\textsci} f0=106\textgreater{}102 L=76\par
70 t L=58\par
91 s L=60 cog=5370\par
73 \ae{} f0=91\textgreater{}84 L=72~ \# and\par
64 n f0=84\textgreater{}84 L=69\par
65 d f0=84\textgreater{}84 L=63\par
59 h f0=84\textgreater{}86 L=64~ \# her\par
77 \textipa{\textrhookschwa} f0=86\textgreater{}79 L=70\par
76 f L=56 cog=2980~ \# french\par
59 \textipa{\textturnr} f0=79\textgreater{}89 L=72\par
83 \textipa{\textepsilon} f0=89\textgreater{}85 L=76\par
70 n f0=85\textgreater{}85 L=69\par
99 t\textipa{\textesh} L=60 cog=3570\par
73 l f0=85\textgreater{}85 L=71~ \# lessons\par
80 \textipa{\textepsilon} f0=85\textgreater{}82 L=76\par
94 s L=61 cog=5370\par
55 \textipa{\textschwa} f0=82\textgreater{}75 L=69\par
64 n f0=75\textgreater{}75 L=69\par
93 z L=62 cog=4480\par
60 w f0=75\textgreater{}72 L=68~ \# were\par
92 \textipa{\textrevepsilon}\textipa{\textlengthmark} f0=72\textgreater{}66 L=74\par
102 \textipa{\textscriptg} f0=66\textgreater{}82 L=54~ \# gone\par
142 \textipa{\textopeno} f0=82\textgreater{}65 L=72\par
110 n f0=65\textgreater{}65 L=59\par
96 \_\par
}
\end{promptbox}

\end{document}